\documentclass[letterpaper]{article} %
\usepackage[preprint]{aaai2027}  %
\usepackage[hyphens]{url}  %
\usepackage{graphicx} %
\usepackage{natbib}  %
\usepackage{caption} %
\usepackage{algorithm}

\usepackage{amsmath,amssymb,amsfonts}
\usepackage{amsthm}
\usepackage{mathtools}
\usepackage{bm}
\usepackage{csquotes}
\usepackage{graphicx}
\usepackage{multirow}
\usepackage{subfig}
\usepackage{mathrsfs}
\usepackage[title]{appendix}
\usepackage{xcolor}
\usepackage{textcomp}
\usepackage{manyfoot}
\usepackage{booktabs}
\usepackage[noend]{algpseudocode}
\newif\ifrevmarks \revmarkstrue

\usepackage{listings}
\usepackage{enumitem}
\usepackage{caption}

\theoremstyle{plain}
\newtheorem{theorem}{Theorem}
\newtheorem{example}[theorem]{Example}
\newtheorem{remark}[theorem]{Remark}
\newtheorem{definition}[theorem]{Definition}
\newtheorem{corollary}[theorem]{Corollary}
\newtheorem{proposition}[theorem]{Proposition}
\newtheorem{lemma}[theorem]{Lemma}
\newtheorem{hypothesis}[theorem]{Hypothesis}

\usepackage{newfloat}
\usepackage{listings}
\DeclareCaptionStyle{ruled}{labelfont=normalfont,labelsep=colon,strut=off} %
\floatstyle{ruled}
\newfloat{listing}{tb}{lst}{}
\floatname{listing}{Listing}

\usepackage{booktabs}

\copyrighttext{Accepted at AAAI 2027. This is the extended version of the paper, which further includes the complete Supplementary Information.}
\title{Learning to Cooperate with Emergent Reputation and Consequence Reasoning}
\author{
    Tianyu Ren\textsuperscript{\rm 1,\rm 2},
    Xuan Yao\textsuperscript{\rm 3},
    Yujie He\textsuperscript{\rm 4},
    Xiao-Jun Zeng\textsuperscript{\rm 1},
    Fernando P. Santos\textsuperscript{\rm 5}
}
\affiliations{
    \textsuperscript{\rm 1}The University of Manchester\\
    \textsuperscript{\rm 2}University of Liverpool\\
    \textsuperscript{\rm 3}Nanjing University of Information Science and Technology\\
    \textsuperscript{\rm 4}Fudan University\\
    \textsuperscript{\rm 5}University of Amsterdam\\
    tianyu.ren@liverpool.ac.uk, shiny\_yao@yeah.net, heyj26@m.fudan.edu.cn, x.zeng@manchester.ac.uk, f.p.santos@uva.nl
}

\begin{document}

\maketitle

\begin{abstract}
Indirect reciprocity provides a theoretical foundation for cooperation, wherein individuals build reputations that shape future interactions. Recent work combines reinforcement learning with reputation systems to study cooperation dynamics, but assumes predetermined norms for assigning reputations, restricting applicability in realistic settings with private assessment, underspecified norms, and heterogeneous environments. We present \textbf{L}earning with \textbf{E}mergent \textbf{R}eputation and \textbf{C}onsequence Reasoning (\textbf{LERC}), a framework in which agents jointly learn reputation assessment rules and behavioural strategies from interaction experience. LERC agents anticipate the influence of their actions on future reputational responses and downstream interactions, explicitly considering the feedback between behaviour and social evaluation through consequence-aware reasoning. LERC agents also use an attention-based representation to support context-sensitive reputation assignment. Analytically, we prove that consequence-aware reasoning enlarges the basin of attraction for cooperative equilibria once reputations stabilise. Empirically, LERC outperforms recent baselines, achieving context-sensitive evaluation and sustained cooperation. Reputation-based cooperation can therefore emerge in learning agents under decentralised execution and without predefined norms.
\end{abstract}

\begin{links}
    \link{Project page and code}{https://tyren.page/lerc/}
\end{links}

\section{Introduction}
Cooperation is essential to effective multi-agent systems (MAS), underpinning coordination in domains such as autonomous vehicles and distributed resource allocation~\cite{tacchetti2025deep}. Sustaining cooperation remains however challenging in social dilemmas, where locally rational decisions conflict with system-level efficiency~\cite{hilbe2018evolution}. Designing mechanisms that ensure stable cooperation is therefore central to scalable artificial societies~\cite{dafoe2021cooperative}. Indirect reciprocity (IR) provides a principled solution by linking current behaviour to future benefits through reputation and social norms~\cite{shi2025unified}. Agents accumulate reputation through cooperative behaviour, shaping subsequent responses. Reputation updates depend on normative evaluations, observed behaviours and contextual information~\cite{fehr2018normative,santos2021complexity}. As environments scale and diversify, social norms must encode richer interaction contexts. %
This creates a computational trade-off: overly simple norms fail to capture realistic interaction dynamics~\cite {barfuss2025collective} while highly expressive ones may increase reasoning and learning overhead~\cite{santos2021complexity}. Addressing this complexity–tractability tension requires computational frameworks that balance expressiveness with efficiency.

Multi-agent reinforcement learning (MARL) provides a computational framework for implementing IR in complex environments, modelling aggregate actions while retaining learning agents with arbitrary sophistication levels~\cite{leibo2017multi}. Conversely, IR offers MARL a mechanism to move beyond selfish reward maximisation through reputation-based incentives. Within this setting, social norms serve as behavioural protocols either imposed centrally via institutional rules~\cite{koster2022spurious} or emerging endogenously through learned compliance~\cite{vinitsky2023learning}, enabling principled treatment of collective action problems and supporting the formalisation of artificial ethics in MAS~\cite{du2023review}. Despite IR being a promising mechanism, robust cooperation remains difficult even with reputations. Reputation systems must aggregate distributed information while remaining efficient and manipulation-resistant~\cite{ren2025bottom}. Conventional IR assumes universal consensus and uniform evaluation criteria, yet partial observability and decentralised learning induce heterogeneous, private reputations. This divergence can escalate into harsh evaluations that undermine cooperation and trigger collapse~\cite{bae2025indirect}. Furthermore, prescriptive norms require domain knowledge and external enforcement, while bottom-up reputation methods often downgrade to reward shaping, limiting downstream consequence modelling across heterogeneous environments~\cite{li2024aligning}. This motivates our framework, where the consequences of actions on future reputations are explicitly modelled across MAS settings.

Here, we propose \textbf{LERC}, a framework for \textbf{L}earning with \textbf{E}mergent \textbf{R}eputation and \textbf{C}onsequence Reasoning, in which agents learn context-dependent reputation evaluations and strategically adapt their behaviour accordingly. LERC extends the actor-critic paradigm by incorporating consequence reasoning into value estimation during centralised training, while supporting decentralised execution through opponent reputation modelling. A decoupled evaluation policy allows agents to anticipate how their actions will be assessed and responded to by others. We further integrate attention-based representation learning for selective contextual processing and introduce a counterfactual baseline to decompose interaction-specific value contributions. To build intuition for consequence reasoning, we also provide an analytical argument and evaluate LERC in matrix games and spatiotemporally extended Sequential Social Dilemmas (SSDs)~\cite{leibo2017multi}. Results show that LERC produces context-sensitive evaluations and promotes sustained cooperation across diverse scenarios.

Our contributions are threefold. First, we formalise IR in mixed-motive MARL under private assessment and show how context-dependent evaluation emerges without predefined norms. Second, we introduce LERC, a dual-policy framework in which reputation persists as an internal state entering value estimation and a counterfactual term measures the effect of an observed agent on the ego agent's return. It needs neither a shared reward nor opponent parameters. Third, we show analytically that consequence reasoning enlarges the cooperative basin of attraction in a stylised evolutionary game-theoretical setting; we further show empirically that LERC outperforms recent baselines. Together, these results suggest a tractable route to reputation-based cooperation where norms are unknown in advance.

\section{Related work}
\textbf{Cooperation and Indirect Reciprocity (IR)}.
IR explains cooperation among unrelated individuals~\cite{santos2021complexity}. Canonical models assume public reputations and classify norms from first-order rules to high-order hierarchies~\cite{santos2016social}, with eight leading norms shown to stabilise cooperation~\cite{ohtsuki2006leading}. However, shared reputation is restrictive~\cite{feinberg2014gossip}. In practice, individuals hold heterogeneous observational perspectives, interpret interactions differently, and adhere to divergent normative standards~\cite{kawakatsu2024stereotypes}, yielding private reputation systems with subjective assessments~\cite{murase2023indirect,krellner2026we}. Recent work shows cooperation can still emerge under private reputation via quantitative assessments~\cite{schmid2023quantitative}, aggregate observation~\cite{michel2024evolution}, empathy~\cite{radzvilavicius2019evolution}, and rapid gossip~\cite{kawakatsu2024mechanistic}. However, these models still rely on simplistic representations that may not capture microscale behaviours~\cite{barfuss2025collective}, leaving open how IR supports cooperation when individuals possess sophisticated cognition in contextual environments.

\noindent\textbf{Cooperative MARL}.
MARL provides a computational framework for studying cooperation in complex environments~\cite{leibo2017multi,fatima2024learning}. Existing work separates team-based settings with shared rewards from mixed-motive cases that instantiate social dilemmas~\cite{liu2026llm}. The latter, particularly SSDs, require advanced MARL to model fine-grained behaviour in spatiotemporally extended settings, where naïve algorithms often converge to Pareto-dominated equilibria~\cite{fan2024optimal}. A common remedy is intrinsic rewards~\cite{hostallero2020inducing}, derived from reciprocity~\cite{zhou2024reciprocal}, altruistic or moral preferences~\cite{tennant2023modeling}, or structured incentives such as reward transfer~\cite{kong2024learning}, selective interaction~\cite{ren2024enhancing}, and peer incentivisation~\cite{tilbury2025dynamic}. However, mixed-motive MARL faces persistent challenges such as scalability to larger populations, high-dimensional exploration, convergence problems when multiple equilibria exist and the emergence of complex and opaque policies~\cite{wugcmEA,yuan2024multiagent}. More scalable, principled and transparent approaches are needed.

\noindent\textbf{Reputation and Social Norms in MARL}.
Reputation and social norms provide interpretable mechanisms for cooperative emergence in MAS~\cite{anastassacos2021cooperation}. They are often implemented top-down, with agents enforcing institutionalised normative structures and sanctioning violators~\cite{koster2022spurious} from negative rewards~\cite{santos2018social} to interaction exclusion~\cite{ren2023reputation}. Bottom-up approaches instead let decentralised reputation assignment emerge through interactions~\cite{xu2019cooperation}. Recent work studies convergence toward shared norms, including norm classifiers learned from public sanctions~\cite{vinitsky2023learning}, Bayesian norm inference~\cite{oldenburg2024learning}, dynamic contract negotiation~\cite{christoffersen2023get} and reputation-based reward shaping~\cite{ren2025bottom}. Nevertheless, top-down methods require substantial prior domain knowledge, while bottom-up methods treat reputation assignment only as an auxiliary signal for reward shaping. How present actions shape future assessments and responses thus remains open, calling for frameworks that model reputational consequence and remain robust where norms are \textit{a priori} unknown. We propose and analyse such a framework, and Section~\ref{sec: SI_relation_to_existing} sets out its relation to counterfactual, opponent-shaping and reward-shaping methods.

\section{Preliminaries}

\noindent\parshape 9
  0pt \columnwidth  0pt \columnwidth
  0pt 0.49\columnwidth  0pt 0.49\columnwidth  0pt 0.49\columnwidth
  0pt 0.49\columnwidth  0pt 0.49\columnwidth  0pt 0.49\columnwidth
  0pt \columnwidth
\rlap{\hspace{0.51\columnwidth}\raisebox{-1.9\baselineskip}[0pt][0pt]{%
\begin{minipage}[t]{0.49\columnwidth}
    \vspace{0pt}%
    \centering
    \footnotesize
    \captionsetup{skip=3pt}%
    \setlength{\tabcolsep}{5pt}
    \renewcommand{\arraystretch}{0.8}
    \begin{tabular}{@{}ccc@{}}
        \toprule
        P1/P2 & $C$ & $D$ \\
        \midrule
        $C$ & $(R,R)$ & $(S,T)$ \\
        $D$ & $(T,S)$ & $(P,P)$ \\
        \bottomrule
    \end{tabular}
    \captionof{table}{Matrix-form game.}
    \label{table:matrix_payoff}
\end{minipage}}}%
\textbf{Matrix Social Dilemmas}.
Matrix games provide a minimal formalism for social dilemmas. Consider a population of~$N$ agents, indexed by $i\in \{1,$ $\dotsc,N\}$, engaging in repeated symmetric one-shot pairwise interactions. In each round, agent $i$ is randomly matched with opponent $j$ and selects an action $a^{i,j} \in \{C,D\}$, where $C$ denotes cooperation and $D$ defection. Tab.~\ref{table:matrix_payoff} gives the payoff: $R$ the reward for mutual cooperation, $P$ the punishment for mutual defection, $T$ the temptation payoff for unilateral defection, and $S$ the sucker's payoff for cooperating against a defector. Following the normalisation in~\cite{santos2006evolutionary}, we set $R = 1$ and $P = 0$, with $0 \leq T \leq 2$ and $-1 \leq S \leq 1$ so that $T$ and $S$ determine the dilemma types, detailed in Tab.~\ref{table: SI_social_dilemma_type}.

\begin{figure*}[!t]
\centering
\includegraphics[width=0.86\linewidth]{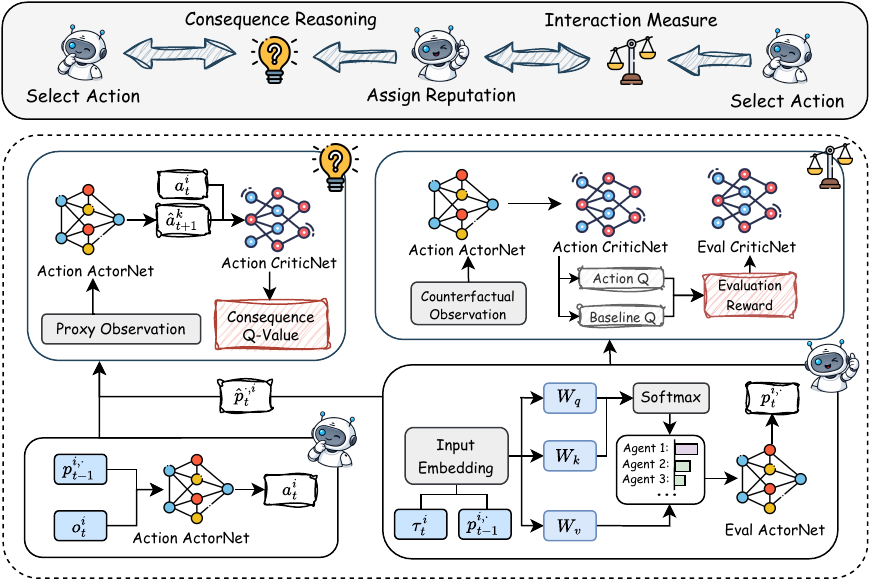}
\caption{Overview of LERC. Consequence reasoning generates proxy observations to anticipate the responses of observable agents, producing consequence-aware Q-values for the behaviour policy update. An evaluation policy infers reputations from observed actions and contextual features, while a counterfactual baseline captures social influence between agents.}
\label{fig: framework}
\end{figure*}

\noindent\textbf{Reputation and Social Norm}. Agents form private assessments through interaction. Let $p^{i,j}$ denote the reputation assigned by agent $i$ to agent $j$. These reputations are subjective: evaluations of the same individual may differ across observers. Agents are labelled good (G) or bad (B), with semantic meaning emerging endogenously, and $p^{i,j}\in[0,1]$ is a continuous score in which a higher value means a better standing. Each agent's strategy comprises two components. An action rule $\pi_{\theta^i}(C\mid p^{i,j})$ specifies the probability of cooperating with agent $j$ contingent on $j$'s perceived reputation. An assessment rule $\pi_{\eta^k}(\mathrm{G}\mid p^{k,j},a^{i,j})$ gives the probability that observer $k$ assigns G to agent $i$ after observing action $a^{i,j}$ toward recipient $j$, where $k$'s own perception of $j$ sets how the action is judged. Reputation updates are norm-based mappings from observed interactions and prior reputations to revised evaluations. Four standard fixed norms serve as baselines, of which Image Scoring (IS) rates cooperation good and defection bad and Simple Standing (SS) also accepts defection against bad recipients. Stern Judging (SJ) further rejects cooperation with them, whereas Shunning (SH) accepts only cooperation with good ones.

\noindent\textbf{Markov Games and Sequential Social Dilemma}. The SSD extends matrix games with spatial and temporal dynamics while preserving the mixed-motive structure. We model the interaction as an $N$-player Partially Observable Markov Game (POMG)~\cite{perolat2017multi}, defined as $\mathcal{M} =\langle\mathcal{S},{\mathcal{O}^i},{\mathcal{A}^i},\mathcal{T},{\mathcal{R}^i}\rangle$ with state space $\mathcal{S}$. At each time-step agent $i$ receives a local observation $o^i\in\mathcal{O}^i$ that partially reflects the true state $s$ and selects an action $a^i \in \mathcal{A}^i$, forming a joint action $\bm{a} = (a^1,\dots,a^N)$. The environment transitions according to the stochastic kernel $\mathcal{T}:\mathcal{S}\times\mathcal{A}^1\times\cdots\times\mathcal{A}^N \to \Delta(\mathcal{S})$, where $\Delta(\mathcal{S})$ denotes the probability simplex, and each agent receives an individual reward $r^i = \mathcal{R}^i(s,\bm{a})$. Agents optimise independent policies $\pi^i(a^i\mid o^i)$ to maximise the expected discounted return $V^i_{\boldsymbol{\pi}}(s_0)=\mathbb{E}_{\boldsymbol{a}_t \sim \boldsymbol{\pi},\, s_{t+1} \sim \mathcal{T}(s_t,\boldsymbol{a}_t)}\!\left[\sum_{t=0}^{\infty} \gamma^t \mathcal{R}^i(s_t,\boldsymbol{a}_t)\right]$ with discount factor $\gamma\in[0,1]$, where bold variables denote joint quantities. $\mathcal{M}$ is an SSD when its induced payoff structure satisfies the defining inequalities for social dilemmas.

\section{Methodology} \label{sec: methodology}

As shown in Fig.~\ref{fig: framework}, LERC adopts a dual-policy architecture wherein each agent maintains a behaviour policy for action selection and an evaluation policy for reputation modelling, parametrised by $\theta^i$ and $\eta^i$. During execution, $\pi_{\theta^i}$ selects actions to maximise expected returns given the local observation and private reputation estimates, while $\pi_{\eta^i}$ refreshes that reputation state from observed trajectories and prior judgements. The two components form one coupled loop in which reputation is the shared internal state.

\subsection{Overall Structure and Problem Formulation} \label{sec: method_problem}
Under the POMG, LERC adopts centralised training with decentralised execution (CTDE)~\cite{lowe2017multi}, augmented with reputation and consequence reasoning. Centralisation means that training shares the local observations and actions of the agents within agent $i$'s observation range, whereas the trajectory $\tau_t^j$ records the behaviour of agent $j$ that agent $i$ observes up to step $t$. Opponent rewards, parameters and reputation assignments are never accessed at any phase, and execution uses local observations with private reputation. At time-step $t$, agent $i$ maintains assignments $\bm{p}_{t-1}^i$ and anticipates others' evaluations of itself $\hat{p}_t^{\cdot,i}$, derived from interaction contexts $c_t^{i,j}=(\tau_t^j, p_{t-1}^{i,j})$ aggregated into the set $\mathcal{C}_t^i$ over agent $i$ and those it observes. The observer-side counterpart $\hat{c}_t^{\cdot,i}$ is formed from $\tau_t^i$ and agent $i$'s self-assessment $p_{t-1}^{i,i}$. The reputation-augmented CTDE reformulation is:
\begin{equation}\label{eq: ctde}
\footnotesize
    \begin{aligned}
        \text{CT} &:  Q^i_t(o^i_t,\bm{a}_t,\bm{p}^{i}_{t-1},\hat{p}^{\cdot,i}_{t}),  \ \ \ \hat{p}^{\cdot,i}_{t}\sim \pi_{\eta^i}(\hat{p}^{\cdot,i}_{t}\mid\hat{c}^{\cdot,i}_{t}) \\
        \text{DE} &: \pi_{\theta^i}(a^i_t\mid o^i_t,\bm{p}^{i}_{t-1}), \ \ \ \ \bm{p}^{i}_{t-1}\sim \pi_{\eta^i}(\bm{p}^{i}_{t-1}\mid\mathcal{C}^i_{t-1}) \ .  \\
    \end{aligned}
\end{equation}

Others' reputation assignments are never shared, so the CT row draws $\hat{p}^{\cdot,i}_{t}$ from agent $i$'s own $\pi_{\eta^i}$. Under an online cross-validation scheme, the evaluation policy is updated on the most recent trajectory, so reputation estimates track evolving strategies. For brevity, we absorb the reputation state into the observation and write $o^i_t$ hereafter for the local observation paired with $\bm{p}^i_{t-1}$, with detailed training and update procedures provided in Algorithm~\ref{alg: lerc}.

\begin{algorithm}[t]
\caption{LERC training, run by every agent $i$}\label{alg: lerc}
\small
\algrenewcommand\algorithmicindent{1em}
\textbf{Input}: episode length $H$, update intervals $U_\theta$ and $U_\eta$
\begin{algorithmic}[1]
\State Initialise $\theta^i$, $\eta^i$ and buffer $\mathcal{D}^i$
\For{each episode}
    \State Reset the environment, draw $\bm{p}^i_0$ at random
    \For{$t=1,\dots,H$}
        \State Act $a^i_t\sim\pi_{\theta^i}(\cdot\mid o^i_t,\bm{p}^i_{t-1})$ \Comment{Eq.~\eqref{eq: ctde}}
        \State Execute $a^i_t$, receive $r^i_t$
        \State Assess $\bm{p}^i_t\sim\pi_{\eta^i}(\cdot\mid\mathcal{C}^i_t)$ \Comment{Eqs.~\eqref{eq: ctde},~\eqref{eq: attention_context}}
        \State Store $(o^i_t,\bm{a}_t,r^i_t,\mathcal{C}^i_t,\bm{p}^i_t)$ and the shared $o^k_t$ in $\mathcal{D}^i$
        \State Sample a batch $\mathcal{B}$ from $\mathcal{D}^i$
        \If{$t \bmod U_\theta=0$} \Comment{consequence reasoning}
            \State Anticipate $\hat p^{\,\cdot,i}_{t}\sim\pi_{\eta^i}(\cdot\mid\hat c^{\,\cdot,i}_{t})$ \Comment{Eq.~\eqref{eq: ctde}}
            \State Build $\hat o^k_{t+1}\leftarrow(o^k_t,\hat p^{\,\cdot,i}_{t})$,\; $k\in\{i\}\cup\mathcal{I}_i(t)$
            \State Predict $\hat a^k_{t+1}\sim\pi_{\theta^i}(\cdot\mid\hat o^k_{t+1})$
            \State Update $\theta^i$ with $Q^i_{\text{cons}}$ \Comment{Eqs.~\eqref{eq: action_adv_function},~\eqref{eq: policy_gradient}}
        \EndIf
        \If{$t \bmod U_\eta=0$} \Comment{interaction measure}
            \State Compute $\text{SR}^{i,j}_{\eta^i}$, $r^{\text{eval}\mid i,j}_t$, $j\in\mathcal{I}_i(t)$ \Comment{Eqs.~\eqref{eq: social_relationship},~\eqref{eq:eval_reward}}
            \State Update $\eta^i$: fit $Q^{i,j}_{\eta}$ by $\mathcal{L}_Q$, then $\pi_{\eta^i}$ \Comment{Eq.~\eqref{eq:eval_loss}}
        \EndIf
    \EndFor
\EndFor
\end{algorithmic}
\end{algorithm}

\subsection{Learning Actions with Consequence Reasoning} \label{sec: method_action}
Consequence reasoning lets agents anticipate how current actions shape future responses from locally observable agents. Let $\mathcal{I}_i(t)\subseteq\{1,\dots,N\}\setminus\{i\}$ denote the local interaction set of agents within $i$'s observation range at time $t$. A local one-step look-ahead defines the consequence-aware value as
\begin{equation}\label{eq: action_adv_function}
 \footnotesize
Q^i_{\text{cons}}(o^i_t, \bm{a}_t)
\;=\;
r^i_t
\;+\;
\gamma\,
\mathbb{E}_{\substack{\hat a^k_{t+1}\,\sim\,\pi_{\theta^i}(\cdot\mid\hat o^k_{t+1}) \\[2pt] k\,\in\,\{i\}\cup\mathcal{I}_i(t)}}
\!\left[\,
Q^i_{\theta}\!\left(\hat o^i_{t+1},\,\hat{\bm{a}}_{t+1}\right)
\right],
\end{equation}
where $Q^i_{\theta}$ is the behaviour critic, $\hat{\bm{a}}_{t+1}=(\hat a^k_{t+1})_{k\in\{i\}\cup\mathcal{I}_i(t)}$ collects the predicted local actions as $\bm{a}_t$ collects the realised ones, and $\hat o^k_{t+1}$ is the proxy observation built from $k$'s local observation $o^k_t$ together with the anticipated reputation update $\hat p^{\,\cdot,i}_{t}$ induced by $\bm{a}_t$. Since opponent parameters and reputation assignments are inaccessible, agent $i$ approximates the responses of agents in $\mathcal{I}_i(t)$ using its own policies $(\pi_{\theta^i},\pi_{\eta^i})$ as surrogates: $\pi_{\eta^i}$ produces $\hat p^{\,\cdot,i}_{t}$ which is projected into $\hat o^k_{t+1}$, and $\pi_{\theta^i}(\cdot\mid\hat o^k_{t+1})$ then yields $\hat a^k_{t+1}$. The consequence value $Q^i_{\text{cons}}$ enters the policy-gradient target during training and is not invoked at action selection. The league evaluation in Section~\ref{sec:LERC_in_SSD} tests the policies against heterogeneous partners beyond self-play. Unlike reward-shaping approaches that treat reputation as a scalar re-weighting of the environment reward~\cite{ren2025bottom}, LERC keeps the reputation update produced by $\pi_{\eta^i}$ as an internal state of $Q^i_{\text{cons}}$, coupling behaviour and evaluation learning within each rollout. The behaviour policy is optimised via gradients of its objective $J_t$:
\begin{equation}\label{eq: policy_gradient}
\footnotesize
\nabla_{\theta^i} J_t(\pi_{\theta^i}, \pi_{\eta^i}) = \mathbb{E}_\pi \Big[\nabla_{\theta^i} \log \pi_{\theta^i}(a^i_t  \mid o^i_t)\,
Q^i_{\text{cons}}(o^i_t, \bm{a}_t) \Big],
\end{equation}
with standard entropy regularisation, coefficients reported in Tab.~\ref{table:SI_training_params}. Internalising anticipated reactions makes optimisation foresighted and socially aware at the cost of one additional critic forward pass.

\subsection{Learning Evaluations with Interaction Measure} \label{sec: method_evaluation}
Each agent maintains an evaluation policy $\pi_{\eta^i}$ that produces updated reputation assessments for observable agents. Self-attention lets agent $i$ focus on salient behavioural signals when forming these evaluations. Reputations are computed as $\bm{p}^{i}_t = f^i\big(g^i(\bm{\tau}^i_t,\bm{p}^i_{t-1}), \bm{c}^i_t\big)$, where $g^i(\bm{\tau}^i_t,\bm{p}^i_{t-1})$ encodes the behavioural trajectories and prior assignments in $\mathcal{C}^i_t$ and $f^i(\cdot)$ is a multilayer perceptron mapping the resulting features to reputation. The context vector $\bm{c}^i_t$ summarises local interaction histories via scaled dot-product attention~\cite{vaswani2017attention}:
\begin{equation}\label{eq: attention_context}
  \footnotesize     \bm{c}^i_t=\sum_{j\in\mathcal{I}_i(t)}\alpha^{i,j}_tv^{i,j}_t  =\sum_{j\in\mathcal{I}_i(t)}\alpha^{i,j}_t h\left(W_v g^i(\tau^j_t, p^{i,j}_{t-1})\right),
\end{equation}
where $v^{i,j}_t = h(W_v\, e^{i,j}_t)$ is the value vector, $h$ is an element-wise nonlinearity and $e^{i,k}_t = g^i(\tau^k_t,\, p^{i,k}_{t-1})$ for $k \in \{i\} \cup \mathcal{I}_i(t)$ is the per-agent embedding, with $p^{i,i}_{t-1}$ agent $i$'s self-assessed reputation. The attention weights follow the scaled dot-product form $\alpha^{i,j}_t = \operatorname{softmax}_j\bigl((W_q e^{i,i}_t)^\top (W_k e^{i,j}_t) / \sqrt{d_k}\bigr)$ with learned projections $W_q$, $W_k$, $W_v$ and key dimension $d_k$. The query encodes agent $i$'s current evaluation perspective and the key encodes agent $ j$'s behavioural signature as perceived by $i$, so the weights concentrate evaluative capacity on agents whose behaviour deviates from collective norms or carries particular consequence in the current context. To ground reputation updates in interaction outcomes, we extend the notion of Social Relationship (SR)~\cite{kong2024learning} using counterfactual reasoning. For agent pair $(i,j)$ with $j\in\mathcal{I}_i(t)$, we define:
\begin{equation} \label{eq: social_relationship}
 \footnotesize
    \text{SR}^{i,j}_{\eta^i}(o^i_t,\bm{a}_t)= Q^i_{\theta}(o^i_t,\bm{a}_t)-\sum_{\hat{a}^{j}_t}\pi_{\theta^i}(\hat{a}^{j}_t|\hat{o}^j_t)Q^i_{\theta}\left(o^i_t,(\bm{a}^{-j}_t,\hat{a}^{j}_t)\right),
\end{equation}
which measures the marginal contribution of agent $j$’s realised action to agent $i$'s value relative to a counterfactual baseline, where $\bm{a}^{-j}_t$ denotes the actions of the agents other than $j$. The proxy observation $\hat{o}^j_t$ is built from $j$'s local observation $o^j_t$ together
with agent $i$'s reputation assignments $\bm{p}^i_{t-1}$. SR then defines the evaluation reward that trains $\pi_{\eta^i}$:
\begin{equation}\label{eq:eval_reward}
 \footnotesize
r^{\text{eval} \mid i,j}_t = \text{SR}^{i,j}_{\eta^i}(o^i_t, \bm{a}_t) \cdot \tanh\left( \frac{p^{i,j}_{t-1} - 0.5}{k} \right),
\end{equation}
where $k>0$ controls the reputation sensitivity. We set $k=0.1$ by default, with robustness across different orders of magnitude reported in Section~\ref{sec: SI_k_sensitivity}. The reward is positive when SR and the deviation of $p^{i,j}_{t-1}$ from the midpoint $0.5$ have the same sign and negative otherwise. Scaling social impact by reputation deviation aligns assigned reputation with observed cooperative behaviour, so accurate assessments yield higher rewards and misjudgements are penalised. The evaluation critic parametrised by $\eta^i$ is optimised by loss:
\begin{equation}
 \footnotesize
    \mathcal{L}_{Q}(\pi_{\eta^i},\pi_{\theta^i})=\frac{1}{|\mathcal{B}|}\sum_{\mathcal{B}} \left[ \hat{R}^{\text{eval}\mid i,j}_t-Q^{i,j}_{\eta}(\tau^j_t, p^{i,j}_{t-1})\right]^2,
    \label{eq:eval_loss}
\end{equation}
where $\hat{R}^{\text{eval}\mid i,j}_t$ is the discounted return of the evaluation reward and $\mathcal{B}$ a batch of sampled experiences. The evaluation actor $\pi_{\eta^i}$ is then updated accordingly with $Q^{i,j}_\eta$.

\subsection{Analytical Support for Consequence Reasoning} \label{sec: method_analysis}
LERC learns behaviour and assignment jointly, so the full coupled dynamics resist closed-form treatment. We therefore analyse consequence-aware strategy dynamics at the reputation fixed point under predefined norms, assuming as in prior analyses~\cite{michel2024evolution} that reputation converges faster than strategy adaptation.

\begin{figure}[t]
    \centering
    \includegraphics[width=0.72\linewidth]{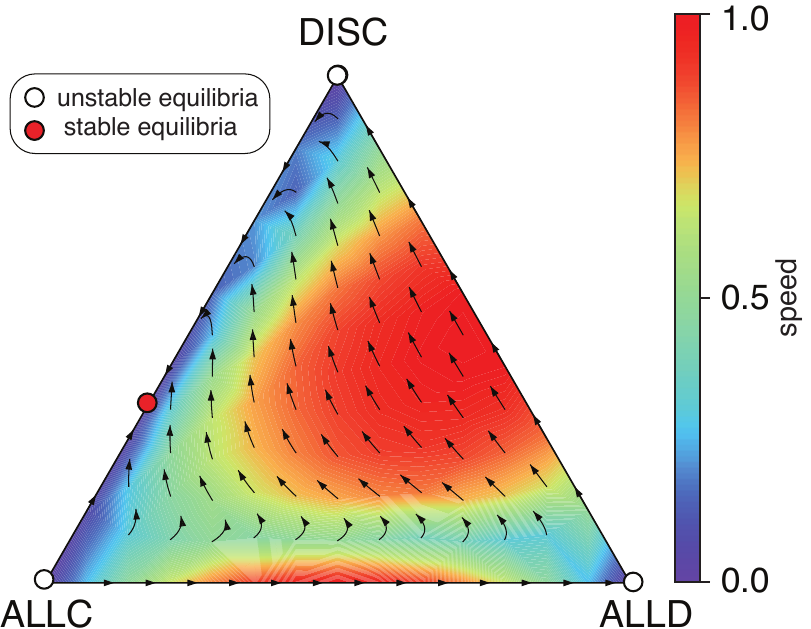}
    \caption{{Consequence reasoning shifts equilibrium away from defection, introducing a new equilibrium point where discriminator (DISC) and unconditional cooperator (ALLC) agents coexist. Arrows represent the direction of evolution under replicator dynamics and background colour its speed.}}
    \label{fig: simplex}
\end{figure}

\begin{figure*}[!t]
\centering
\includegraphics[width=0.95\linewidth]{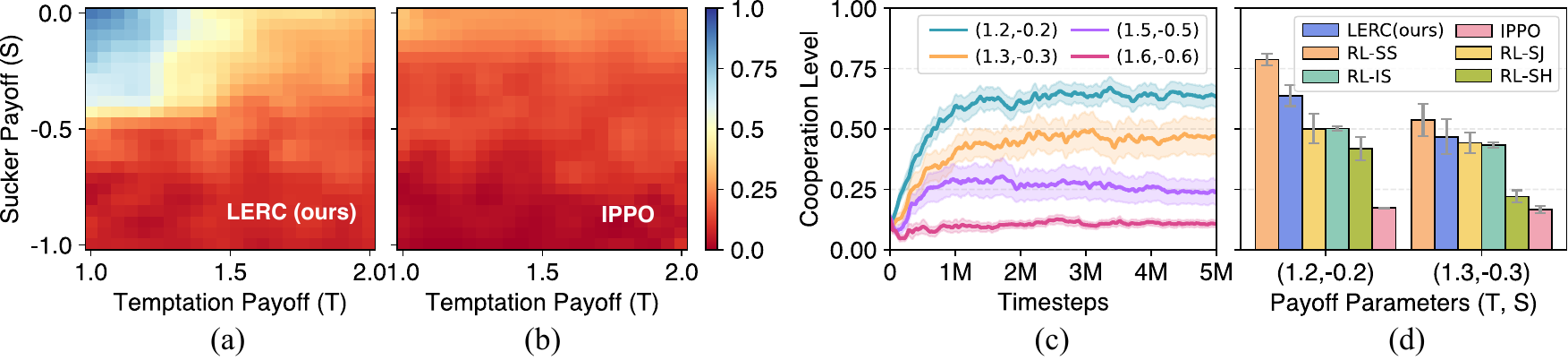}
\caption{Cooperation in the matrix PD for different combinations of temptation $T$ and ``sucker's'' payoff $S$. (a) LERC with learned reputations and (b) IPPO conditioned on opponents’ previous actions; blue is full cooperation, red full defection. (c) LERC learning curves for selected configurations with confidence intervals. (d) LERC against reputation-based learning under fixed social norms: Image Scoring (RL-IS), Simple Standing (RL-SS), Stern Judging (RL-SJ) or Shunning (RL-SH).}
\label{fig: matrix_performance}
\end{figure*}

\begin{example}[Donation Game]\label{ex:donation}
Each round, two agents are drawn at random as donor and recipient, and the donor decides whether to incur a cost $c$ to provide a benefit $b>c>0$. Three strategies compete under four fixed social norms: unconditional cooperation (ALLC), unconditional defection (ALLD), and reputation-based discrimination (DISC).
\end{example}

Consequence reasoning incorporates anticipated future returns, so the average payoff of each strategy combines its immediate interaction payoff with a discounted future component that captures the reputational impact of present actions, weighted by the discount factor $\omega\in[0,1]$ (see Eqs.~\eqref{eq: SI_payoff_x}--\eqref{eq: SI_payoff_z}). Let $\upsilon_x$, $\upsilon_y$ and $\upsilon_z$ denote the frequencies of ALLC, ALLD and DISC and $G(t)$ the fraction of agents holding a good reputation at time $t$. A fixed norm $d$ labels each action toward a good or a bad recipient as good or bad. We first establish the convergence of reputations.

\begin{theorem}[Reputation Convergence]\label{thm:rep_convergence}
For any strategy frequencies $\upsilon_x,\upsilon_y,\upsilon_z > 0$ with $\upsilon_x+\upsilon_y+\upsilon_z = 1$ and any fixed norm $d \in \{0,1\}^4$ whose label depends on the action, under execution and perception errors in $(0,1)$, the reputation update has a unique fixed point $G^* \in [0,1]$ and $G(t) \to G^*$ from every initial aggregate $G(0) \in [0,1]$.
\end{theorem}

The update is affine in $G$, and its slope has modulus below one unless the norm ignores the action. The Banach fixed-point theorem then applies, with the proof in Section~\ref{sec: SI_repu_dynamics}. With reputations at this fixed point, the expected payoffs derived in Section~\ref{sec: SI_derivation_strategy} give the following result.

\begin{corollary}[Basin Enlargement]\label{cor:basin}
Consequence reasoning for large enough $\omega$ enlarges the basin of attraction for the cooperative ALLC-DISC equilibrium relative to the reputation-only baseline ($\omega = 0$) that converges to full defection.
\end{corollary}

Fig.~\ref{fig: simplex} shows a stable cooperative equilibrium under the image-score norm with full results, baselines and derivations in Figs.~\ref{fig: appendix_simplex_ode}--\ref{fig: appendix_simplex_ode_baseline} and Section~\ref{sec:SI_theoretical_analysis}. The corollary isolates the $\omega$-weighted future payoff, and Eq.~\eqref{eq: action_adv_function} is its counterpart in LERC, where the anticipated assessment of agent $i$ sets its partners' predicted actions in the value target.

\section{Experiments}

\subsection{Experimental Setup} \label{sec: exp_setup}

We evaluate three settings of increasing complexity. The \textit{matrix game} instantiates Tab.~\ref{table:matrix_payoff}, with main results on the Prisoner's Dilemma (PD) and the remaining dilemmas in Section~\ref{sec: SI_different_dilemmas}. LERC agents never observe the previous joint action and rely solely on private reputation estimates. The \textit{coin game} extends this to an SSD~\cite{lerer2017maintaining} in which coloured coins spawn randomly on a grid. Collecting a same-colour coin yields a reward while collecting another agent's coin penalises that agent, so greedy play returns zero overall. Observations combine spatial state with agent-specific reputation. Beyond the standard two-agent $3\times3$ setting (N2G3), we evaluate larger arenas with more agents. \textit{Commons Harvest Open} (Harvest) is a large-scale SSD from Melting Pot 2.0~\cite{agapiou2022melting} where apples regrow at a rate depending on nearby apples and fully depleted patches never recover. This creates a long-horizon trade-off between short-term overharvesting and sustainable resource use. Animations are available on the project page.

\noindent\textbf{Baselines}.
In matrix games, we compare against Independent PPO (IPPO)~\cite{schulman2017proximal} and reputation-based learning under predefined social norms (RL-IS, RL-SS, RL-SJ, RL-SH) without consequence reasoning. In SSDs, we add LR2~\cite{ren2025bottom}, reward shaping from learned reputation; AdAlign~\cite{duque2025advantage}, advantage-based gradient shaping; LOLA~\cite{foerster2017learning}, second-order opponent shaping with access to the true opponent parameters; and COMA~\cite{foerster2018counterfactual}, centralised-critic counterfactual baselines. Every other method trains on individual rewards. COMA and LOLA are restricted to the coin game, since COMA's shared team return and LOLA's single opponent are undefined in the Harvest substrate. Harvest adds two non-learning references bounding both scales: Exploiter ignores regrowth and Random acts uniformly. Results average 12 seeds with $95\%$ confidence intervals. Sections~\ref{sec: SI_environment_setup}--\ref{sec: SI_baseline_methods} detail environments, training and baselines.

\subsection{LERC Promotes Cooperation in Matrix Games} \label{sec: result_matrix}

  \begin{figure}[!t]
    \centering
\includegraphics[width=0.90\linewidth]{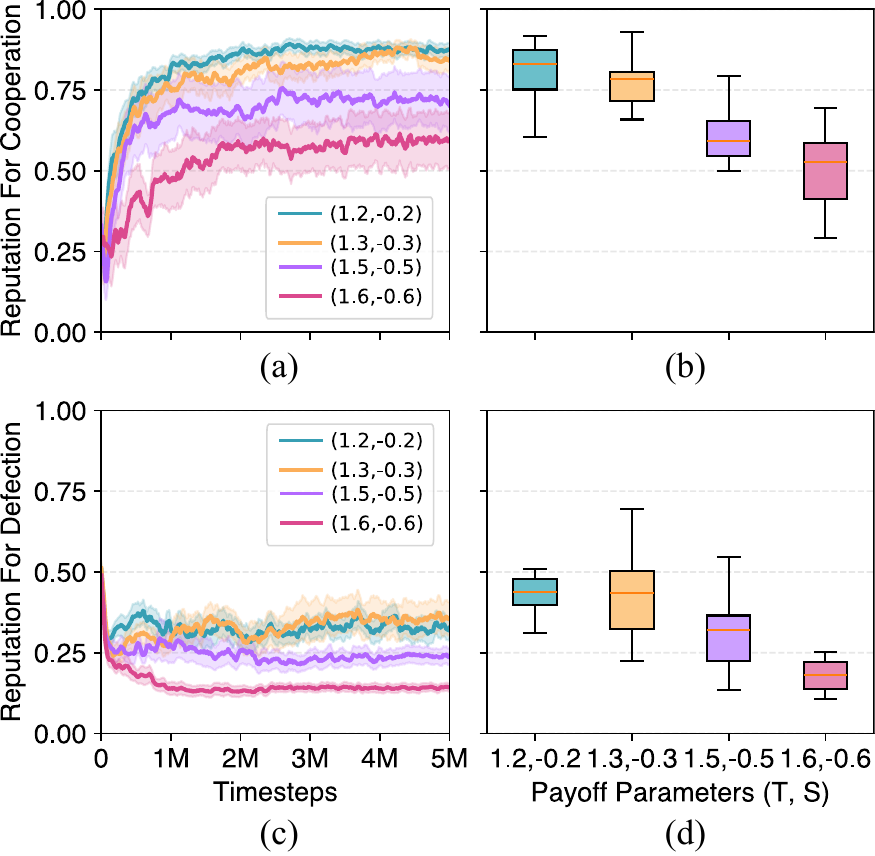}
    \caption{Reputation and conditional behaviour of LERC in the matrix PD. (a, c) Opponent reputation conditional on action taken. (b, d) Reputation assignment after training.}
    \label{fig: matrix_repu}
\end{figure}

\begin{figure*}[!t]
\centering
\includegraphics[width=0.95\linewidth]{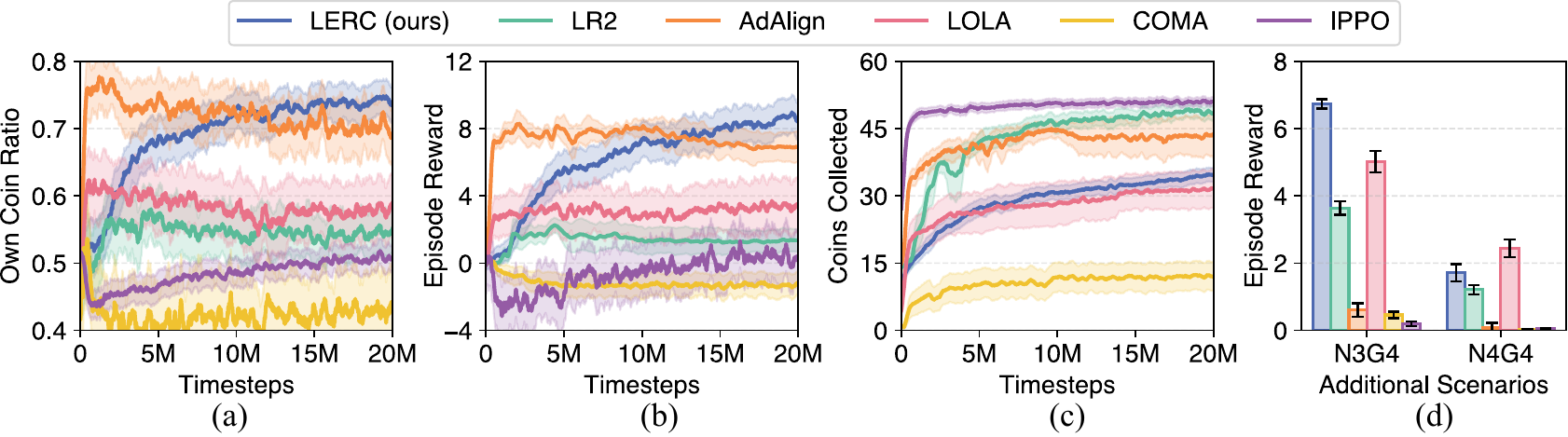}
\caption{Learning curves in the coin game. (a) Proportion of own coins collected, (b) Episode reward per agent and (c) Coins collected per episode by both agents. (d) Performance comparison in two extended coin game variants.}
\label{fig: coin_performance}
\end{figure*}

We first evaluate LERC in the matrix PD. Figs.~\ref{fig: matrix_performance}(a, b) reveal the emergent cooperation region (in blue), showing that LERC consistently outperforms IPPO and that its cooperation declines gradually as $T$ rises and $S$ falls. These gains stem from integrating reputation learning with consequence-aware value estimation. Learning curves in Fig.~\ref{fig: matrix_performance}(c) show a brief decline over the first 0.2M timesteps in the two strongest settings, followed by stable or increasing cooperation with low variance, indicating progressive refinement of context-dependent evaluation. Compared with behaviour learning under fixed norms (Fig.~\ref{fig: matrix_performance}(d)), tolerant norms perform better under weak dilemmas, which is expected given the added complexity of learning reputation assignments. Tab.~\ref{table: SI_matrix_performance_comparison} further shows that no fixed norm leads in all three dilemmas, whereas LERC learns its rule in each and exceeds IPPO in all six configurations. LERC also remains effective beyond pairwise interaction as validated for groups in Section~\ref{sec: SI_group_interaction}.

We then examine the joint dynamics of assignment and behaviour. Fig.~\ref{fig: matrix_repu} reports the reputation that an opponent receives after its action, for cooperators in the first row and defectors in the second. Figs.~\ref{fig: matrix_repu}(b, d) show that the learned evaluation rates cooperation above defection, with cooperators receiving high reputations and defectors lower ones. These patterns are consistent with the reputational feedback that Corollary~\ref{cor:basin} isolates. Figs.~\ref{fig: matrix_repu}(a, c) further show that this separation forms early in training and persists. Under severe dilemma, reputational ambiguity weakens consequence reasoning and reduces cooperation. Nonetheless, LERC robustly sustains cooperation across a broad parameter range without fixed norms or behavioural constraints.

We further train LERC at $(T,S)=(1.2,-0.2)$ in a population of nine agents, two of which are fixed to ALLD. Tab.~\ref{table: SI_fixed_defectors} shows that the learners rate ALLD far below one another and cooperate with ALLD at $0.20$ against $0.61$ among themselves. Cooperation among learners remains close to that of the all-LERC population at this setting and is lower when consequence reasoning is removed.

\subsection{LERC Scales to Sequential Social Dilemmas}
\label{sec:LERC_in_SSD}

\begin{figure}[!t]
    \centering
    \includegraphics[width=0.90\linewidth]{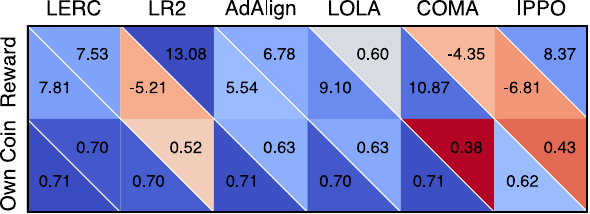}
    \caption{League results of LERC in the coin game. Each cell gives LERC's value below, and its opponent's above.}
    \label{fig: coin_league_results}
    \end{figure}

    \begin{figure}[!t]
    \centering
    \includegraphics[width=0.90\linewidth]{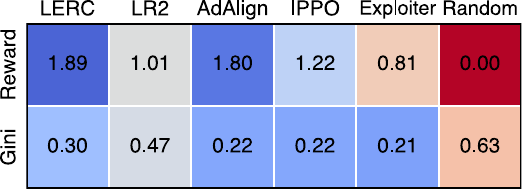}
    \caption{Normalised reward and Gini coefficient of apple-collection payoffs in Harvest under self-play evaluation, with reward 0 for Random and 1 for the best Exploiter episode.}
    \label{fig: harvest_eval_result}
\end{figure}

We first compare LERC with baselines in the coin game. As shown in Fig.~\ref{fig: coin_performance}, IPPO collects the largest number of coins but does so indiscriminately, corresponding to mutual defection and negative reward. COMA performs worse still. LERC agents instead learn to prioritise coins of their own colour. LR2 is the closest reputation baseline but collects more coins while retrieving fewer own-colour coins and obtaining much lower episodic rewards. This gap separates direct reputation-based reward shaping from LERC's consequence-aware use of reputation as a learned social-evaluative state for anticipating future responses. AdAlign shapes the gradient by the opponent advantage and converges fastest, exceeding LERC on the own-coin ratio early in training. The gain is not retained: both its own-coin ratio and its reward decay thereafter while LERC continues to improve and ends highest on each.

League results in Fig.~\ref{fig: coin_league_results} come from frozen self-play policies paired in the standard two-player game, where IPPO and LR2 exploit LERC and leave its own reward negative. The full pairwise evaluation in Fig.~\ref{fig: appendix_coingame_full_league_results} shows only LERC yields a clearly positive joint reward against IPPO at $1.56$, with LR2 and AdAlign near zero at $0.27$ and $0.26$. In this evaluation every method obtains its highest joint reward when it is paired with LERC. Fig.~\ref{fig: coin_performance}(d) reports scaling to more agents and larger arenas, where episode reward alone cannot separate cooperative from exploitative play, since larger arenas supply more coins and reward indiscriminate collection. LR2 and LOLA gain on this metric for that reason, but the league exposes the cost, as LERC returns around $9$ against LOLA while LOLA collects close to zero. LOLA is formulated for two agents, so each learner applies the second-order correction to one sampled opponent. Section~\ref{sec: SI_reduce_dilemma_coingame} supports robustness under reduced penalties. In Harvest, we report normalised episode reward and the Gini coefficient of apple-collection payoffs.  Fig.~\ref{fig: harvest_eval_result} shows LERC attains a reward level with AdAlign's and above the rest at a Gini between AdAlign and LR2, with Random earning nothing at the highest inequality and Exploiter the lowest at under half LERC's reward since its agents all follow one greedy rule. Section~\ref{sec: SI_harvest_further} further shows that the two lowest earners under LERC collect more than those under IPPO and LR2. Against pretrained overharvesting bots in two test scenarios, frozen LERC agents collect $2.5$ and $5.1$ times as many apples as Random agents and more than AdAlign and LR2 in both.

\begin{figure}[t]
    \centering
    \includegraphics[width=0.90\linewidth]{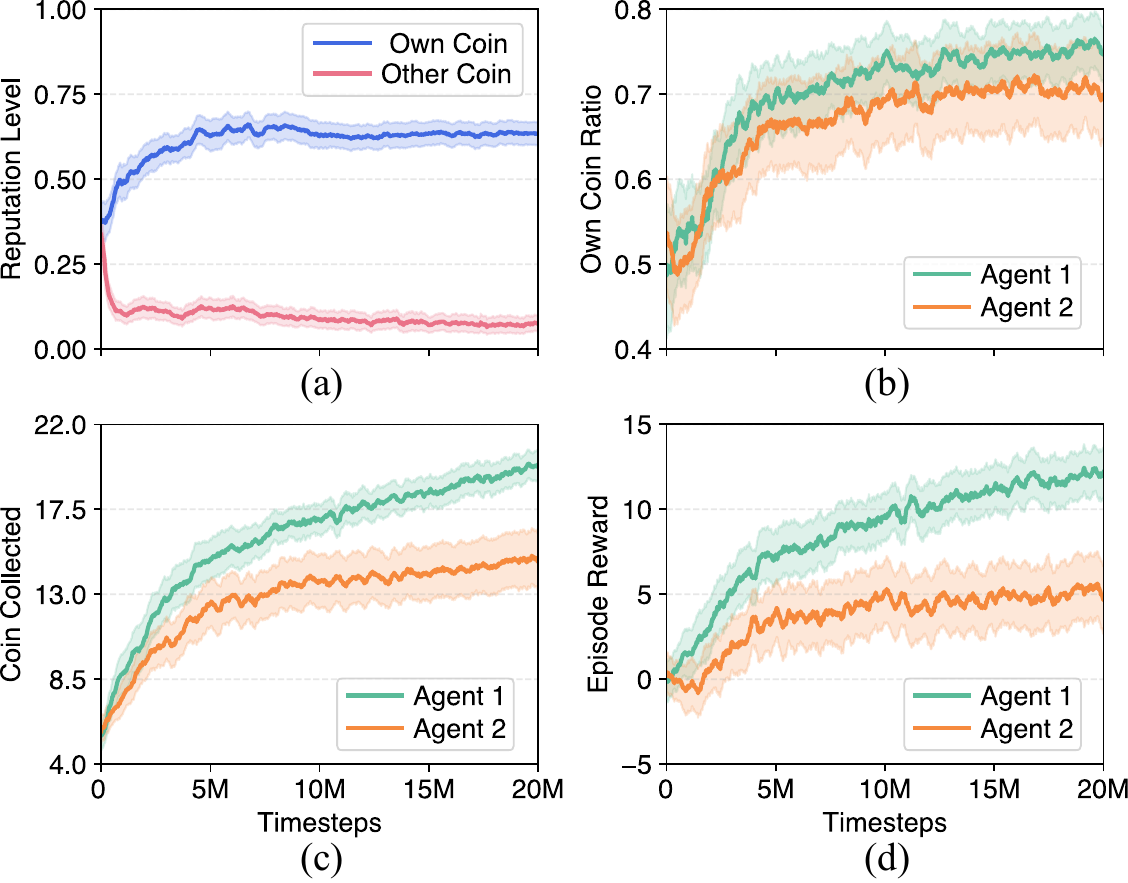}
    \caption{Head-to-head coin game. (a) Reputation dynamics, (b) Own-coin ratio, (c) Coins collected, (d) Episode reward. }
    \label{fig: coin_analysis}
\end{figure}

Fig.~\ref{fig: coin_analysis} examines the instantaneous reputations LERC agents assign to coin-collection behaviours and the resulting actions. Agents discriminate between actions, assigning substantially higher reputations to collecting their own coins, which links reputation with behavioural consequences and encourages more prosocial choices.  Both agents favour collecting own-colour coins at roughly $78\%$ and $70\%$ (Fig.~\ref{fig: coin_analysis}(b)). Interestingly, the former adopts a more active collection pattern, collecting about a third more coins overall and achieving a higher reward. This asymmetry is compatible with Zero-Determinant strategies~\cite{press2012iterated}, which describe self-favouring payoff relations that can persist in social interaction. It is not imposed as an explicit objective and emerges alongside cooperation, with both agents improving on mutual defection while one obtains the larger payoff.

\subsection{Ablation and Sensitivity Analysis}
Finally, we isolate LERC's components using four variants, each named after the module it retains. CR keeps consequence reasoning only and IM the interaction measure only, both with the attention head. CR-IM keeps both modules but replaces attention with standard pooling. Repu is a naïve baseline in which agents learn reputation assignment through independent PPO with no other LERC component.

\begin{figure}[t]
    \centering
    \hspace{-1em}
    \subfloat[Cooperation level\label{fig:sub1}]{%
        \includegraphics[width=0.47\columnwidth]
        {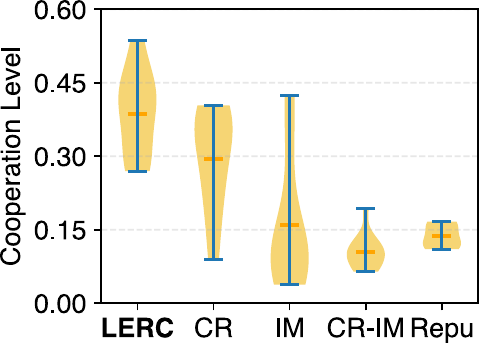}%
    }
    \hfill
    \subfloat[Assigned reputation\label{fig:sub2}]{%
        \includegraphics[width=0.47\columnwidth]
        {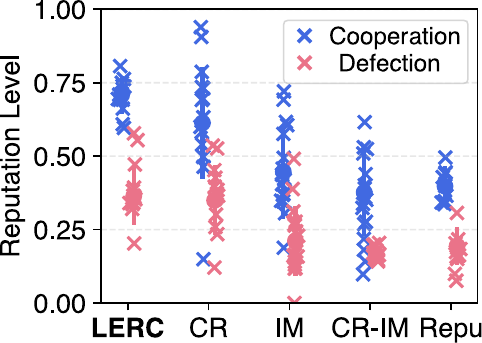}%
    }

\subfloat[Coin game metrics]{
    \label{table:ablation_coin}
    \footnotesize
    \setlength{\tabcolsep}{2pt}
    \begin{tabular}{@{}llllll@{}}
    \toprule
     & \textbf{LERC} & CR & IM & CR-IM & Repu \\
    \midrule
    Own Coin   & \textbf{0.74}\scriptsize{$\pm$.06} & 0.65\scriptsize{$\pm$.10} & 0.59\scriptsize{$\pm$.10} & 0.68\scriptsize{$\pm$.02} & 0.58\scriptsize{$\pm$.06} \\
    Reward     & \textbf{8.6}\scriptsize{$\pm$3.1} & 5.3\scriptsize{$\pm$4.1} & 3.4\scriptsize{$\pm$4.0} & 5.4\scriptsize{$\pm$1.2} & 3.2\scriptsize{$\pm$2.5} \\
    Coins      & 34.5\scriptsize{$\pm$4.9} & 32.6\scriptsize{$\pm$4.3} & 33.5\scriptsize{$\pm$5.8} & 29.8\scriptsize{$\pm$4.8} & 35.2\scriptsize{$\pm$3.2} \\
    Own Rep.   & 0.64\scriptsize{$\pm$.15} & 0.64\scriptsize{$\pm$.15} & 0.56\scriptsize{$\pm$.09} & 0.57\scriptsize{$\pm$.16} & \textbf{0.81}\scriptsize{$\pm$.10} \\
    Other Rep. & \textbf{0.07}\scriptsize{$\pm$.07} & 0.09\scriptsize{$\pm$.11} & 0.13\scriptsize{$\pm$.06} & 0.07\scriptsize{$\pm$.05} & 0.10\scriptsize{$\pm$.18} \\
    \bottomrule
    \end{tabular}
}
    \caption{Ablation study of consequence reasoning (CR) and the interaction measure (IM). (a-b) Cooperation and reputation assignment in the matrix PD at $(T,S)=(1.4,-0.4)$. (c) Metrics in the coin game.}
    \label{fig:ablation_for_all}
\end{figure}

In the matrix game the full model outperforms every ablated variant (Figs.~\ref{fig:ablation_for_all}(a, b)), and additional payoff settings confirm the robustness of the integrated architecture. CR-IM degrades most sharply and falls below Repu, since without attention it cannot construct distinctive representations for different actions. Attention is therefore central to context-sensitive evaluation, because agents must compare multiple opponents before acting. Section~\ref{sec: SI_matrix_ablation} shows that the attention heads modulate focus across agents and produce differentiated contextual signals. The coin game follows a similar trend (Fig.~\ref{fig:ablation_for_all}(c)): CR-IM ranks second in the simpler two-agent setting, yet LERC discriminates behaviours more sharply and performs better overall. CR and IM underperform the full design in both environments despite retaining attention, so neither module alone accounts for the gain. We also examine the reputation sensitivity parameter $k$ in the evaluation reward and Fig.~\ref{fig: appendix_k_sensitivity} confirms that cooperation remains stable across various orders of magnitude, degrading only when the evaluation signal becomes excessively diffuse. The dual-policy architecture is the principal practical cost of LERC, requiring approximately $1.5\times$ the training time of LR2 and $2.6\times$ that of IPPO in the coin game (Tab.~\ref{table:SI_compute_cost}). Execution cost remains close to IPPO since consequence reasoning is confined to training and each agent performs only one additional forward pass through the evaluation policy.

\section{Conclusion} \label{sec: conclusion}
We presented \textbf{L}earning with \textbf{E}mergent \textbf{R}eputation and \textbf{C}onsequence Reasoning (\textbf{LERC}), a framework with decentralised execution in which agents learn to evaluate one another and sustain cooperation without predefined norms. Analytically, consequence-aware reasoning enlarges the basin of attraction for cooperative equilibria once reputations stabilise. Empirically, it outperforms recent baselines across matrix games and spatiotemporally extended social dilemmas. No single fixed norm leads in every matrix game, whereas LERC learns its assessment rule in each. Ablations confirm the complementary roles of consequence reasoning, the interaction measure and attention.

Despite promising results, we note four limitations in our study: 1) The analysis assumes reputations that converge faster than strategies and one shared norm, since heterogeneous norms resist closed-form treatment, so the theory characterises the mechanism and not the full learned dynamics. 2) Agents anticipate others through their own policies as surrogates, which is inexact under heterogeneous partners, though in the league every method obtains its highest joint reward when paired with LERC. 3) Training requires the local observations and actions of observable agents. 4) The SSD evaluation is capped at the seven agents of the Harvest substrate. Per-agent cost scales with the observed neighbourhood and not the population, so the ceiling is the substrate and not the framework.

These limitations suggest relevant directions for future work, including training from observed behaviour alone, the analysis of alternative spatially and temporally embedded public goods dilemmas such as Cleanup, considering gossip to accelerate reputational consensus and heterogeneous or human-AI settings where agents adapt their normative reasoning to zero-shot partners.

\section*{Acknowledgements}
TR received funding from the Leverhulme Trust via the Leverhulme Research Centre for Functional Materials Design and a travel grant from ELIAS (GA No.~101120237). The authors would like to acknowledge the assistance given by Research IT and the use of the Computational Shared Facility at The University of Manchester. FPS acknowledges funding by the Dutch Research Council (NWO) under the grant with ID https://doi.org/10.61686/PFXHK05886.

\bibliography{references}

\onecolumn

\setcounter{section}{0}
\setcounter{equation}{0}
\setcounter{figure}{0}
\setcounter{table}{0}
\setcounter{theorem}{0}
\setcounter{algorithm}{0}
\renewcommand{\thesection}{S\arabic{section}}
\renewcommand{\theequation}{S\arabic{equation}}
\renewcommand{\thefigure}{S\arabic{figure}}
\renewcommand{\figurename}{Supplementary Figure}
\renewcommand{\thetable}{S\arabic{table}}
\renewcommand{\tablename}{Supplementary Table}
\renewcommand{\thetheorem}{S\arabic{theorem}}
\renewcommand{\thealgorithm}{S\arabic{algorithm}}
\captionsetup[figure]{labelsep=colon}
\captionsetup[table]{labelsep=colon}

\setcounter{secnumdepth}{3}

\makeatletter
\def\addcontentsline#1#2#3{%
  \addtocontents{#1}{\protect\contentsline{#2}{#3}{\thepage}{}%
                     \protected@file@percent}}
\def\subsubsection{\@startsection{subsubsection}{3}{\z@}%
                                 {-3.25ex\@plus -1ex \@minus -.2ex}%
                                 {1.5ex \@plus .2ex}%
                                 {\normalfont\normalsize\bfseries}}
\makeatother

\begin{center}
  {\Large\bfseries Supplementary Information for\\[0.3em]
   Learning to Cooperate with Emergent Reputation and Consequence Reasoning\par}
\end{center}

\tableofcontents
\clearpage

\section{Broader Impacts}
\label{sec:SI_broader_impacts}
This work bridges multi-agent reinforcement learning with social mechanisms studied in evolutionary game theory, computational social science and evolutionary biology, specifically reputation dynamics and indirect reciprocity. Cooperation in mixed-motive settings has been identified as a central yet underdeveloped capability for artificial agents intended to operate in human-populated environments such as autonomous driving, decentralised resource allocation and human and AI teaming. By learning reputation assignments and consequence-aware behaviour directly from interaction, instead of hand-crafted norms or centralised enforcement, our framework contributes both a methodological pathway for sustaining cooperation in decentralised systems and a computational lens through which the emergence of cooperation itself can be studied.

Beyond algorithmic applications, we see our framework as a testbed for hypotheses central to the study of cooperation. Questions about how reputation shapes prosocial behaviour, how evaluative norms co-evolve with strategies and how cooperation can stabilise without centralised enforcement have been studied in biology, economics and anthropology, but often under assumptions of shared information and simple agents. Learning-based methods provide a complementary setting in which these mechanisms can be instantiated with cognitively richer agents in dynamic environments, and compared against analytical predictions. Our result that consequence-aware reasoning enlarges the basin of attraction for cooperative equilibria illustrates this role concretely, linking a MARL-implementable cognitive mechanism to an established measure of collective cooperative intelligence. We therefore view this line of work as contributing to a broader interdisciplinary effort to understand cooperative collective intelligence, with potential to inform both the design of socially aligned AI systems and scientific theories of human and animal sociality. However, as with any mechanism for coordinating decentralised agents, reputation-based coordination could in principle be repurposed for collusive behaviour in multi-agent markets or online platforms; we therefore view this as foundational research intended for academic study.

\section{Formal Analysis of Consequence-Aware Strategy Dynamics}\label{sec: SI_theoretical}
This section provides the formal analysis of consequence-aware strategy dynamics underlying the proposed Learning with Emergent Reputation and Consequence Reasoning (LERC) framework. Since a closed-form characterisation of the coupled evolution of action strategies and reputation assessments is not generally available, we follow standard analytical practice in indirect reciprocity (IR) and analyse the mechanism through reputation and strategy dynamics. The argument has two stages. First, for any fixed strategy mixture and defined social norm, reputations converge to a unique fixed point. Second, with reputations at this fixed point, the replicator dynamics over strategies admit closed-form analysis under consequence reasoning, yielding the basin enlargement of cooperative equilibria. The analysis therefore provides theoretical support for why the policies subsequently learned by LERC can sustain cooperation. In the following, we first define the interaction strategies and social norms used in the analysis, then establish reputation convergence, and finally derive the consequence-aware strategy dynamics.

\subsection{Interaction Strategies and Social Norms} \label{sec: SI_rules_norms}
\paragraph{Game Scenario.} We consider a pairwise donation game within a well-mixed population of size $N$ ($N \gg 1$), in which agents repeatedly engage in a one-shot manner. In each interaction, one agent is randomly assigned the role of donor and the other of recipient. If the donor chooses to cooperate ($\mathbf{C}$), they incur a cost $c$ to provide a benefit $b$ to the recipient, where $0 < c < b$. If the donor defects ($\mathbf{D}$), no cost is incurred and no benefit is given. This interaction can be mapped to a symmetric matrix game with canonical payoffs: mutual cooperation ($R = b-c$), temptation to defect ($T = b$), sucker’s payoff ($S = -c$), and mutual defection ($P = 0$).

Consistent with the formulation in the main text, we model agents' reputations as binary values: good ($\mathbf{G} = 1$) or bad ($\mathbf{B} = 0$). Agents adopt strategies that condition their behaviour on the recipient’s reputation. Reputations themselves are assessed and updated according to a shared social norm. We assume that reputations are public and observable to all agents.

\paragraph{Interaction Strategies.} We represent an interaction strategy by a tuple $p = (p^G, p^B)$, where $p^R$ denotes the probability of cooperating with a recipient whose reputation is $R \in \{\mathbf{G}, \mathbf{B\}}$. In this analysis, we consider the following three strategies:
\begin{itemize}[leftmargin=2em]
    \item Unconditional Cooperation (ALLC or $x$), the agent always cooperates, irrespective of the recipient’s reputation:
    \begin{equation*}
        p_x=(1,1) .
    \end{equation*}
    \item Unconditional Defection (ALLD or $y$), the agent always defects:
    \begin{equation*}
        p_y=(0,0) .
    \end{equation*}
    \item Discrimination (DISC or $z$), the agent cooperates only with recipients who have a good reputation:
    \begin{equation*}
        p_z=(1,0) .
    \end{equation*}
\end{itemize}

Let $\upsilon_p$ denote the frequency of strategy $p$ in the population, with $\sum_p \upsilon_p = 1$ and $\upsilon_p>0$. $\Pi_p$ is discounted total payoff of strategy $p$ (defined in Section~\ref{sec: SI_derivation_strategy}). We assume that each agent follows one of the above strategies and updates its strategy via payoff-biased imitation. In the limit of an infinitely large population, this yields the well-known replicator dynamics~\cite {taylor1978evolutionary}:
\begin{equation}
    \frac{d\upsilon_p}{dt} = \upsilon_p\left(\Pi_p - \sum_{p \in P} \upsilon_p \Pi_p\right),
\end{equation}
where $P$ is the set of all strategies. This system is defined on the simplex $S_3 = \{(f_1, f_2, f_3) \mid f_1$ $+ f_2 + f_3 = 1,\ f_i \geq 0 \}$. Each vertex of the simplex represents a monomorphic population and corresponds to a fixed point of the dynamics.

\paragraph{Social Norms.} A social norm specifies an assessment rule that assigns reputations based on observed behaviour. We consider second-order norms, which evaluate the donor's action in relation to the recipient's reputation. Each norm can be defined as a binary vector:
\begin{equation*}
    d=(d_{CG},d_{CB},d_{DG},d_{DB})\in\{0,1\}^4,
\end{equation*}
where the entry $d_{AR}$ denotes whether an action $A\in\{C,D\}$ toward a recipient of reputation $R \in \{{G}, {B} \}$ is considered good (1) or bad (0). For example, $d_{CG} = 1$ means cooperating with a good recipient is considered morally good, while $d_{CB} = 0$ means cooperating with a bad recipient is considered bad.

We consider the following social norms, matching the fixed-norm baselines evaluated in the main paper:
\begin{itemize}[leftmargin=2em]
    \item Image Scoring (IS): A first-order norm that evaluates the donor's action independently of the recipient's reputation; cooperation is always good, defection is always bad:
    \begin{equation*}
        d=(1,1,0,0).
    \end{equation*}
    \item Simple Standing (SS): A more tolerant norm that rewards cooperation with any recipient and defection against bad ones:
    \begin{equation*}
        d=(1,1,0,1).
    \end{equation*}
    \item Stern Judging (SJ): A stricter norm that rewards cooperation with good recipients and defection against bad ones, while penalising both defection against good and cooperation with bad:
    \begin{equation*}
        d=(1,0,0,1).
    \end{equation*}
    \item Shunning (SH): The strictest norm, which rewards only cooperation with good recipients and penalises all other behaviours:
    \begin{equation*}
        d=(1,0,0,0).
    \end{equation*}
\end{itemize}
These social evaluations are observable to all agents, and all agents are assumed to share the same norm for moral judgment.

\paragraph{Error.} Following the traditional setting~\cite{ohtsuki2006leading}, we incorporate two types of errors: strategy execution error and reputation perception error. With probability $\epsilon_e$, an intended cooperative act is mistakenly executed as defection. In expectation, the effective cooperation probabilities under execution error can be represented as:
\begin{equation}
    \mathbb{E}_{\epsilon_e}(p_i)=\left((1-\epsilon_e)p^G_i,(1-\epsilon_e)p^B_i\right),
\end{equation}
where $p_i$ is the intended strategy. For instance, an ALLC agent will cooperate with probability $(1-\epsilon_e)$ regardless of the recipient's reputation.

We then model reputation perception error. With probability $\epsilon_p$, a DISC agent perceives a good recipient as bad or a bad recipient as good when conditioning its action on reputation. The same error also affects whether a DISC agent perceives a potential interaction partner as good when deciding whether to cooperate with that partner. If $G_i$ denotes the underlying good-reputation probability of strategy $i$, then the perceived good-reputation probability under this noise is:
\begin{equation}
\mathbb{E}_{\epsilon_p}(G_i) = (1 - \epsilon_p)G_i + \epsilon_p(1 - G_i).
\end{equation}

\subsection{Consequence-Aware Replicator Dynamics}\label{sec: SI_repu_dynamics}

\begin{hypothesis}[Separation of Timescales]\label{hyp:timescale} Following the standard approach in indirect reciprocity literature~{\cite{michel2024evolution, ohtsuki2007global, smit2024learning}}, we assume that reputation updates occur at a much faster timescale than strategy updates. Concretely, for fixed strategy frequencies $\upsilon_x,\upsilon_y,\upsilon_z$, the reputation dynamics converge to a unique fixed point $G^*(\bm{\upsilon})$ before the strategy composition changes. Hence, in the analysis of reputation convergence, the strategy frequencies are treated as constants.
\end{hypothesis}

Let $G_p(t)$ denote the fraction of agents using strategy $p\in\{x,y,z\}$ who hold a good reputation at time $t$. Accordingly, the fraction of agents with a bad reputation under strategy $p$ is given by $B_p(t)=1-G_p(t)$. The overall fraction of the population holding a good reputation at time $t$, denoted $G(t)$, is defined as:

\begin{equation}\label{eq: SI_overall_repu}
    G(t)=\sum_{p\in P}\upsilon_pG_p(t),
\end{equation}
For the reputation convergence analysis, we initialise reputations as $G_x(0)=G_y(0)=G_z(0)=1$ and derive a recurrence relation for $G_p(t)$. This initial condition specifies the starting point of the reputation trajectory. The payoff analysis in the following Section uses the steady-state reputations obtained after this trajectory converges.

\paragraph{Formation of Reputation Dynamics.} Consider a single interaction at time $t$, which falls into one of four types based on the donor's action and the recipient's reputation: $ \{(C,G), (C,B), (D,G), (D,B)\}$. The reputation update depends on the type and is subject to two sources of noise: the execution error $\epsilon_e$, and reputation perception error $\epsilon_p$.

\begin{itemize}[leftmargin=2em]
    \item \textbf{ALLC} always intend to cooperate. However, due to an execution error, a cooperative act may be mistakenly executed as defection. Thus, following the order of four interaction types, the probabilities of actual behaviours $m$ are:
        \begin{align*}
            m_{11} &= (1 - \epsilon_e) G(t{-}1), \ \  m_{12} = (1 - \epsilon_e) B(t{-}1), \\
            m_{13} &= \epsilon_e G(t{-}1), \ \ \ \ \ \ \ \ \  m_{14} = \epsilon_e B(t{-}1).
        \end{align*}
    \item \textbf{ALLD} always defect, so the relevant interaction probabilities are:
        \begin{align*}
            m_{21}=m_{22} &= 0, \ m_{23} = G(t{-}1), \  m_{24} = B(t{-}1).
        \end{align*}
    \item \textbf{DISC} cooperate only with good recipients. With execution and perception errors, their behaviour is given by:
        \begin{align*}
            m_{31} &= (1 - \epsilon_e)(1 - \epsilon_p) G(t{-}1), \\
            m_{32} &= (1 - \epsilon_e) \epsilon_p B(t{-}1), \\
            m_{33} &= G(t-1) - m_{31}, \ \ \ \ m_{34}= B(t-1) - m_{32}.
        \end{align*}
\end{itemize}

We organise the probabilities of interaction outcomes across strategies and recipient reputations using a $3\times4$ matrix $M$, which encodes the expected frequencies of each donor-recipient-outcome combination at time $t-1$:
\begin{equation}
M(t-1)=
\begin{pmatrix}
m_{11} & m_{12} & m_{13} & m_{14} \\
m_{21} & m_{22} & m_{23} & m_{24} \\
m_{31} & m_{32} & m_{33} & m_{34}
\end{pmatrix},
\end{equation}
where each entry $m_{ij}$ is a linear function of $G(t{-}1)$.

We define a reputation assignment rule $d \in \{0,1\}^4$, as introduced in Section~\ref{sec: SI_rules_norms}, where each element of $d$ indicates whether a given donor action leads to a good reputation. The fraction of agents with a good reputation under strategy $p$ is updated according to:
\begin{equation}
    G_p(t) = \sum_{j=1}^{4} m_{pj}(t-1) \cdot d_j.
\end{equation}

According to Eq.~\eqref{eq: SI_overall_repu}, we recursively calculate the group average reputation level $G(t)$ by:
\begin{equation}
    G(t) = [\upsilon_x\ \upsilon_y\ \upsilon_z] \cdot M(t{-}1) \cdot d.
\end{equation}

\paragraph{Reputation Fixed Point.} We now analyse the long-term behaviour of the reputation dynamics by introducing the concept of a fixed point in the reputation update process.

\begin{definition}[Reputation Fixed Point] \label{def:rep_fixed_point}
A value $G^* \in [0,1]$ is called a \emph{reputation fixed point} if it satisfies:
\begin{equation}
    G^* = [\upsilon_x\ \upsilon_y\ \upsilon_z] \cdot M(G^*) \cdot d,
\end{equation}
where $M(G) \in \mathbb{R}^{3 \times 4}$ is the matrix of strategy-dependent interaction outcome probabilities evaluated at the population reputation level $G^*$, and $d \in \{0, 1\}^4$ is the reputation assignment vector encoding the fixed social norm.
\end{definition}
In other words, $G^*$ is a fixed point if, once the population-wide reputation reaches this level, it remains unchanged under further updates. This equilibrium captures the long-term behaviour of the system under fixed strategies, social norms, and noise parameters. We now formally state the conditions under which such a fixed point exists, is unique, and is globally stable.

\begin{theorem}[Existence and Uniqueness of the Reputation Fixed Point]\label{thm:rep_fixed}
For any strategy frequencies $\upsilon_x,\upsilon_y,\upsilon_z$ with $\sum_p \upsilon_p = 1$ and $\upsilon_p > 0$, let $d \in \{0,1\}^4$ be a norm whose label depends on the action, $(d_{CG},d_{CB})\neq(d_{DG},d_{DB})$, and let the execution and reputation perception errors satisfy $\epsilon_e, \epsilon_p \in (0,1)$. Then there exists a unique fixed point $G^* \in [0,1]$ satisfying the reputation update equation $G^*=f(G^*)$. Furthermore, for any initial aggregate reputation level $G(0) \in [0,1]$, the sequence $\{G(t)\}$ generated by the recursive update converges to $G^*$ exponentially fast:
\begin{equation}
    |G(t)-G^*| \le |\beta|^t\, \cdot |G(0)-G^*|.
\end{equation}
\end{theorem}

\begin{proof}
For fixed $\upsilon_x,\upsilon_y,\upsilon_z$ and such a social norm $d$, define $f:[0,1]\to[0,1]$ by
\begin{equation}
   f(G) = [\upsilon_x\ \upsilon_y\ \upsilon_z] \cdot M(G) \cdot d,
\end{equation}
and the reputation dynamics are then given by $G(t+1)=f(G(t))$.

\paragraph{Self-mapping}
We first verify that $f:[0,1]\to[0,1]$. For any $G \in [0,1]$, each entry $m_{ij}$ of $M(G)$ is a linear combination of $G$ and $1-G$ with coefficients determined by $\epsilon_e, \epsilon_p \in (0,1)$. Since these are convex combinations of values in $[0,1]$, we have $m_{ij} \in [0,1]$. Furthermore, each row of $M(G)$ sums to 1 as it represents all possible interaction outcomes for that strategy. The product $M(G) \cdot d$ yields a vector in $[0,1]^3$ since each component is a weighted sum of $d_j \in \{0,1\}$ with weights summing to 1. Finally, $f(G) = \sum_p \upsilon_p [M(G) \cdot d]_p$ is a convex combination of values in $[0,1]$ (as $\sum_p \upsilon_p = 1$), hence $f(G) \in [0,1]$.

\paragraph{Contraction.}
Since each entry of $M(G)$ is linear in $G$, we can write $M(G) = M_0 + G \cdot M_1$ where $M_0$ and $M_1$ are constant matrices. Consequently,
\begin{equation}
f(G)=[\upsilon_x\;\upsilon_y\;\upsilon_z] \cdot M_0 \cdot d + G \cdot[\upsilon_x\;\upsilon_y\;\upsilon_z] \cdot M_1 \cdot d = \alpha + \beta G.
\end{equation}
Thus $f$ is an affine (linear plus constant) function.

The slope $\beta$ can be bounded for any such norm. Let $q^G_p$ and $q^B_p$ be the probabilities that a donor with strategy $p$ cooperates with a good and with a bad recipient once errors are included, so that $q^G_x=q^B_x=1-\epsilon_e$, $q^G_y=q^B_y=0$, $q^G_z=(1-\epsilon_e)(1-\epsilon_p)$ and $q^B_z=(1-\epsilon_e)\epsilon_p$. Then
\begin{equation}
\beta=\sum_{p}\upsilon_p\left(\rho^G_p-\rho^B_p\right),\qquad \rho^G_p=q^G_p\,d_{CG}+(1-q^G_p)\,d_{DG},\qquad \rho^B_p=q^B_p\,d_{CB}+(1-q^B_p)\,d_{DB},
\end{equation}
where $\rho^G_p$ and $\rho^B_p$ are the probabilities that the donor is labelled good after meeting a good and a bad recipient. Both lie in $[0,1]$, so $|\beta|\le 1$, and because every $\upsilon_p>0$, equality requires $\rho^G_p-\rho^B_p$ to equal $1$ for all three strategies or $-1$ for all three. For ALLD this means $(d_{DG},d_{DB})$ is $(1,0)$ or $(0,1)$, and since $0<1-\epsilon_e<1$, for ALLC it further requires $(d_{CG},d_{CB})=(d_{DG},d_{DB})$. Hence $|\beta|<1$ whenever the label depends on the action. The two excluded norms, $d=(1,0,1,0)$ and $d=(0,1,0,1)$, copy or invert the recipient's label whatever the donor does.

\begin{remark}[Contraction coefficient $\beta$] \label{rem:contraction}
For the four social norms considered in this paper, the coefficient $f'(G) = \beta$ can be computed explicitly:
\begin{itemize}
    \item Image Scoring (IS): $\beta = (1-\epsilon_e)(1-2\epsilon_p)\upsilon_z$.
    \item Simple Standing (SS): $\beta = (1-\epsilon_e)[\upsilon_x + (1-\epsilon_p)\upsilon_z] - 1$.
    \item Stern Judging (SJ): $\beta = (1-\epsilon_e)(2\upsilon_x + \upsilon_z) - 1$.
    \item Shunning (SH): $\beta = (1-\epsilon_e)[\upsilon_x + (1-\epsilon_p)\upsilon_z]$.
\end{itemize}
Because $\epsilon_e,\epsilon_p\in(0,1)$ and $\upsilon_x,\upsilon_y,\upsilon_z>0$, each coefficient listed above satisfies $|\beta|<1$.  In particular, IS and SH have coefficients with absolute value strictly below one. For SS, the coefficient lies in $(-1,0)$ because $(1-\epsilon_e)[\upsilon_x+(1-\epsilon_p)\upsilon_z]\in(0,1)$. For SJ, the coefficient lies in $(-1,1)$ because $(1-\epsilon_e)(2\upsilon_x+\upsilon_z)\in(0,2)$. Consequently, $f$ is a strict contraction with Lipschitz constant $L=|\beta|<1$.
\end{remark}

\paragraph{Existence, uniqueness, and convergence.}
By the Banach Fixed Point Theorem, $f$ admits a unique fixed point $G^*$, and the sequence defined recursively by $G(t+1) = f(G(t))$ satisfies:
\begin{align}
   |G(t) - G^*| &=|f(G(t-1))-f(G^*)|
   \\ &\leq |\beta|\cdot |G(t-1) - G^*|
   \\ &\leq |\beta|^t \cdot |G(0) - G^*|
   \\& \to 0 \quad
   \text{as } t \to \infty,
\end{align}
for any initial condition $G(0) \in [0,1]$. Hence, $G^*$ is globally asymptotically stable.

\begin{corollary}[Closed-form fixed point]
From the affine representation $f(G)=\alpha + \beta G$, because $|\beta|<1$, the unique fixed point has the closed form
\begin{equation}
G^*=\frac{\alpha}{1-\beta},
\end{equation}
where $\alpha=f(0)\in [0,1]$ and $\beta=f'(G)$. Since $f$ self-maps $[0,1]$, this fixed point belongs to $[0,1]$.
\end{corollary}
\end{proof}

\subsection{Derivation of Evolutionary Stability} \label{sec: SI_derivation_strategy}
In this section, we analyse the evolutionary stability of strategies under a given social norm by examining their long-term payoffs. Let $\pi_p(t)$  represent the average payoff obtained by agents using strategy $p$ at time $t$. The total long-term performance of a strategy is captured by its discounted cumulative payoff, denoted $\Pi_p$. Formally, the discounted payoff $\Pi_p$ is given by:
\begin{equation} \label{eq: SI_long_term_discount}
    \Pi_p=\sum_{t=1}^\infty\omega^{t-1}\pi_p(t),
\end{equation}
where $\omega$ is a discount factor ($0\leq\omega\leq1$). To reflect the core idea of the proposed LERC framework introduced in the main text, we extend the conventional definition of payoff to incorporate a forward-looking component that reflects consequence reasoning. Each stage-wise payoff $\pi_p(t)$ is therefore composed of two components: an immediate reward obtained through direct interaction, and a future consequence-aware reward derived from the reputational impact of current behaviour. Formally, the reward at time $t$ is expressed as:
\begin{equation}
\pi_p(t)=\pi^{\text{now}}_p(t)+\omega\pi^{\text{future}}_p(t),
\end{equation}
where:
\begin{itemize}
    \item $\pi^{\text{now}}_p(t)$ denotes the expected immediate reward from participating in games at time $t$.
    \item $\pi^{\text{future}}_p(t)$ denotes the expected one-shot payoff at time $t{+}1$ evaluated under the agent's future reputation. So this term is a one-step lookahead at the immediate payoff.
\end{itemize}

The factor $\omega$ on $\pi^{\text{future}}_p(t)$ weights this consequence channel by the same discount applied to future rounds in $\Pi_p$, so consequence reasoning enters the fitness with a one-step horizon. The essence of consequence reasoning lies in recognising that actions at time $t$ influence reputation $G_p(t+1)$, which determines future cooperation probabilities. In the pairwise donation game, an agent receives cooperation in two scenarios: (i) when matched with an ALLC agent, who always cooperates regardless of the recipient's reputation, and (ii) when matched with a DISC agent, who cooperates only if the recipient is believed to have a good reputation. To formalise this, we define $\varphi_p(t)$ as the probability that a DISC agent perceives an agent using strategy $p$ to have a good reputation at time $t$. This term is given by:
\begin{equation}
\varphi_p(t) = (1 - \epsilon_p) G_p(t) + \epsilon_p (1 - G_p(t)).
\end{equation}

Similarly, $\varphi(t)$ denotes the probability that a DISC agent perceives an agent within the population as having a good reputation at time $t$:
\begin{equation}
\varphi(t) = (1 - \epsilon_p) G(t) + \epsilon_p (1 - G(t)).
\end{equation}

\begin{lemma}[Reputation perception]\label{lem:perception}
Given the reputation dynamics from Section~\rm{\ref{sec: SI_repu_dynamics}}, the quantities $\varphi_p(t)$ and $\varphi(t)$ satisfy the same contraction property as $G(t)$; in particular they converge to unique stationary values $\varphi_p^*$, $\varphi^*$ when $G(t)$ converges to $G^*$.
\end{lemma}

\begin{proof}[Proof sketch]
Since $\varphi_p(t)$ and $\varphi(t)$ are affine functions of $G_p(t)$ and $G(t)$ respectively, the convergence follows directly from Theorem~\ref{thm:rep_fixed}.
\end{proof}

Taking these considerations into account, we now derive the reward functions for each strategy. The key innovation is that the future component $\pi^{\text{future}}_p(t)$ explicitly captures how current behaviour shapes next round reputational standing. Each stage-wise payoff combines immediate rewards from current interactions with discounted future consequences that arise through reputational dynamics. This forward-looking mechanism creates strategic incentives beyond myopic optimisation, as agents must balance immediate payoffs against long-term reputational consequences.

\begin{proposition}[Payoff of ALLC]\label{prop:payoff_x}
For unconditional cooperators ($\mathrm{ALLC}, p=x$), the payoff function is:
\begin{equation}\label{eq: SI_payoff_x}
\pi_x(t) = (1 - \epsilon_e) \Big[
\underbrace{\left( \upsilon_x + \varphi_x(t-1) \upsilon_z \right) b - c}_{\pi^{\text{now}}_x(t)}
+ \omega \underbrace{\left( \left( \upsilon_x + \varphi_x(t) \upsilon_z \right) b - c \right)}_{\pi^{\text{future}}_x(t)} \Big].
\end{equation}
\end{proposition}

ALLC agents receive benefits from both unconditional cooperators and reputation-contingent discriminators, but always incur cooperation costs $c$. Therefore, their unconditional cooperation can damage their reputation when helping defectors, potentially reducing $\varphi_x(t)$ over time under certain social norms.

\begin{proposition}[Payoff of ALLD]\label{prop:payoff_y}
For unconditional defectors ($\mathrm{ALLD}, p=y$), the payoff function is:
\begin{equation}\label{eq: SI_payoff_y}
\pi_y(t) = (1 - \epsilon_e) \Big[
\underbrace{\left( \upsilon_x + \varphi_y(t-1) \upsilon_z \right) b}_{\pi^{\text{now}}_y(t)}
+ \omega \underbrace{\left( \upsilon_x + \varphi_y(t) \upsilon_z \right) b}_{\pi^{\text{future}}_y(t)}\Big].
\end{equation}
\end{proposition}

ALLD agents avoid cooperation costs entirely but suffer reputational penalties. Their persistent defection typically leads to low $G_y(t)$, reducing $\varphi_y(t)$ and limiting benefits from discriminators.

\begin{proposition}[Payoff of DISC]\label{prop:payoff_z}
For reputation-based discriminators ($\mathrm{DISC}, p=z$), the payoff function is:
\begin{equation}\label{eq: SI_payoff_z}
\pi_z(t) = (1 - \epsilon_e) \Big[
\underbrace{\left( \upsilon_x + \varphi_z(t-1) \upsilon_z \right) b - \varphi(t-1) c}_{\pi^{\text{now}}_z(t)}
+ \omega \underbrace{\left( \left( \upsilon_x + \varphi_z(t) \upsilon_z \right) b - \varphi(t) c \right)}_{\pi^{\text{future}}_z(t)} \Big].
\end{equation}
\end{proposition}

DISC agents cooperate selectively based on recipient reputation, incurring costs only when helping reputable agents (probability $\varphi(t)$). This selective cooperation typically maintains high $G_z(t)$ under most social norms, ensuring substantial benefits from other discriminators through the term $\varphi_z(t) \upsilon_z$. The reputation feedback loop, whereby current cooperation with good reputation agents yields future benefits, incentivised discriminatory behaviour when the discount factor sufficiently values long-term outcomes. This mechanism exemplifies how consequence reasoning enables the evolution of reputation-based cooperation despite immediate costs.

By substituting $\pi_p(t)$ into the discounted cumulative payoff formula given in Eq.~\eqref{eq: SI_long_term_discount}, we obtain the long-term performance of each strategy. To carry out this computation, it is necessary to know the evolution of the good-reputation proportion $G_p(t)$ for each strategy over time. These are computed recursively using the fixed reputation dynamics specified in Section~\ref{sec: SI_repu_dynamics}, under a fixed social norm $d$.

To facilitate meaningful comparison of strategy effectiveness, we implement payoff normalisation relative to the baseline strategy ALLD, which incurs no cooperation cost and serves as a natural reference point. The normalised evolutionary fitness for each strategy is defined as:
\begin{equation*}
    \tilde{\Pi}_x=\Pi_x-\Pi_y, \quad  \tilde{\Pi}_y=0,  \quad \tilde{\Pi}_z=\Pi_z-\Pi_y
\end{equation*}
This normalisation procedure is applied across four second-order social norms detailed in Section~\ref{sec: SI_rules_norms}. For each norm, we compute the steady-state reputation distributions $G^*_p$ and the corresponding payoff $\pi_p(t)$. Under the assumption of small error terms, we define $\epsilon=\sqrt{\epsilon^2_e+\epsilon^2_p}$.

\subsubsection{Equilibrium and Basin Analysis}
\label{sec:SI_theoretical_analysis}
\paragraph{Image Scoring (IS).} It is defined by the reputation assignment rule $d=(1,1,0,0)$, where cooperation toward any recipients is deemed good, while defection is always bad. Under this norm, we have a linear recursion on $G(t)$ given by:
\begin{equation*}
    G(t)=(1-\epsilon_e)(\upsilon_x+\epsilon_p \upsilon_z)+(1-\epsilon_e)(1-2\epsilon_p)\upsilon_zG(t-1).
\end{equation*}

Since $ G(0)\equiv 1 $, we can obtain
\begin{equation*}
    G(t)=\frac{\alpha(1-\beta^t)}{1-\beta}+\beta^t,
\end{equation*}
where $\alpha=(1-\epsilon_e)(\upsilon_x+\epsilon_p \upsilon_z)$ and $\beta=(1-\epsilon_e)(1-2\epsilon_p)\upsilon_z$ is used to simplify expressions.

Thus, we derive the following normalised payoffs:
\begin{subequations}
\begin{align}
\tilde{\Pi}_x^{\text{IS}} &=  (1 - \epsilon_e)\frac{(1 + \omega) ( \beta b - c)}{1 - \omega},  \\
\tilde{\Pi}_z^{\text{IS}} &= (1-\epsilon_e) \Bigg [ (1-2\epsilon_p)b   \frac{(1-\alpha)(1-\omega-\omega^2 \beta)+(1+\alpha)\omega \beta}{(1-\omega)(1-\omega \beta)} \nonumber \\
&\quad - (1-2\epsilon_p)c \frac{1+(2\alpha+\beta-1)\omega-\omega^2 \beta}{(1-\omega)(1-\omega \beta)} + \frac{\epsilon_p (1+\omega) (\beta b - c)}{1-\omega}  \Bigg].
\end{align}
\end{subequations}

To analyse the evolutionary dynamics between ALLC and DISC strategies, we examine the boundary case where $\upsilon_y = 0$. Under this constraint, with $\upsilon_x + \upsilon_z = 1$, the payoff differential between DISC and ALLC strategies yields:
\begin{align}
\tilde{\Pi}_z^{IS} - \tilde{\Pi}_x^{IS} &=  (1-\epsilon_e)(1-2\epsilon_p)\Bigg [\frac{b\left[(1-\alpha)(1-\omega-\omega^2 \beta)+(1+\alpha)\omega \beta \right] -c\left[1+(2\alpha+\beta-1)\omega-\omega^2 \beta\right]}
{(1-\omega)(1-\omega \beta)}\Bigg]  \nonumber \\
& \quad -(1-\epsilon_e)(1-\epsilon_p)\frac{(1+\omega) (\beta b - c)}{1-\omega} \nonumber \\
&\approx \frac{1}{1 - \omega}
\Bigg[ b \bigg( \epsilon_{e}(1 + \omega) - \frac{2\omega(\epsilon_{e} + \epsilon_{p}\upsilon_{z}) }{1 - \omega \upsilon_z}  \bigg)
+ c \bigg( \epsilon_{p}(1 + \omega) + \frac{2\omega(\epsilon_{e} + \epsilon_{p}\upsilon_{z})}{1 - \omega \upsilon_{z}} \bigg)
 \Bigg] +\mathcal{O}(\epsilon^2).
\end{align}

Without reputation perception errors $\epsilon_p$, we have:
\begin{align}
    \tilde{\Pi}_z^{IS} - \tilde{\Pi}_x^{IS} &= \frac{\epsilon_e }{1-\omega}\Bigg(b \frac{1 - \omega -\omega \upsilon_z -\omega^2 \upsilon_z}{1-\omega \upsilon_z}
    +c \frac{2\omega}{1-\omega \upsilon_z} \bigg) +\mathcal{O}(\epsilon_e^2).
\end{align}

For any fixed $\upsilon_z \in (0,1]$, if $b/c>1/\upsilon_z$, there exists a threshold $\omega^* \in (0,1)$ such that $\widetilde{\Pi}^{IS}_z > \widetilde{\Pi}^{IS}_x$ when $\omega < \omega^\ast$, and $\widetilde{\Pi}^{IS}_z < \widetilde{\Pi}^{IS}_x$ when $\omega > \omega^\ast$. Therefore, an interior coexistence equilibrium appears on the ALLC--DISC edge. Conversely, when $b/c < 1/\upsilon_z$, DISC remains favoured on the edge.

Next, consider the case with reputation perception errors. For small error rates $\epsilon_e, \epsilon_p \ll 1 $, the critical condition for the interior coexistence equilibrium on the ALLC-DISC edge is
\begin{align}
    \label{eq: SI_IS_stable_condition}
    \frac{b}{c}=\frac{2\omega\epsilon_e+[1+\omega+ \omega \upsilon_z(1 -\omega)]\epsilon_p}
    {[1-\omega-\omega\upsilon_z(1+\omega)]\epsilon_e
    +2\omega\upsilon_z\epsilon_p}.
\end{align}
With basic setting $b/c>0$, the denominator $(1-\omega)\epsilon_e+[2\omega \epsilon_p-\omega(1+\omega)\epsilon_e]\upsilon_z$ should be positive.
For $\min{\upsilon_z}=0$,$(1-\omega)\epsilon_e>0$ is always satisfied. For $\max{\upsilon_z}=1$, the necessary and sufficient condition for $(1-\omega)\epsilon_e+[2\omega \epsilon_p-\omega(1+\omega)\epsilon_e]\upsilon_z>0$ is $\omega<\frac{2\epsilon_p-\epsilon_e}{\epsilon_e}$.  Substituting the endpoint condition $\upsilon_z=1$ in Eq. \ref{eq: SI_IS_stable_condition}, a coexistence equilibrium exists.

\paragraph{Simple Standing (SS).} SS forgives defection against those with bad reputations, defined by $d=(1,1,0,1)$,
yields the following normalised $G(t)$:
\begin{equation*}
    G(t)=\frac{1-\beta^{t+1}}{1-\beta},
\end{equation*}
where $\beta=(1-\epsilon_e)[\upsilon_x + (1-\epsilon_p)\upsilon_z]-1$ is used to simplify expressions.

From Eq.~\eqref{eq: SI_long_term_discount} we obtain payoffs:
\begin{subequations}
\begin{align}
\tilde{\Pi}_x^{\text{SS}} &= (1-\epsilon_e) \Bigg[ (1 - \epsilon_e)(1 -2\epsilon_p)
\upsilon_z b \frac{2\omega}{(1-\omega)(1-\omega \beta)} - c \frac{(1+\omega)}{1-\omega}\Bigg], \\
\tilde{\Pi}_z^{\text{SS}} &=  (1-\epsilon_e)
\Bigg[ (1-\epsilon_e)(1 - 2\epsilon_p) \upsilon_z b
\frac{2\omega(1-\epsilon_p)}{(1-\omega)(1-\omega \beta)} \notag\\
&\quad - (1 - 2\epsilon_p)c \frac{(1+\omega+\omega \beta-\omega^2 \beta)}{(1-\omega)(1-\omega \beta)}
-\epsilon_p c \frac{1+\omega}{1- \omega}
\Bigg].
\end{align}
\end{subequations}

When $\upsilon_y=0$,
\begin{align} \label{eq: SI_SS_normalized_payoff}
\tilde{\Pi}_z^{SS} - \tilde{\Pi}_x^{SS} & = (1-\epsilon_e) \Bigg[
- \frac{2\omega(1-\epsilon_e)(1-2\epsilon_p)\epsilon_p \upsilon_z b}{(1-\omega)(1- \omega \beta)}
+ \frac{ \left[-2\omega \beta + (1 +\omega +3 \omega \beta- \omega^2 \beta)\epsilon_p\right]c}{(1-\omega)(1- \omega \beta)}
\Bigg] \nonumber \\
&\approx \frac{-2\omega \epsilon_p \upsilon_zb+[2\omega \epsilon_e  +(1+\omega+2\omega \upsilon_z)\epsilon_p]c}{1-\omega} +\mathcal{O}(\epsilon^2).
\end{align}

Without reputation perception errors, Eq.~\eqref{eq: SI_SS_normalized_payoff} is rewritten as
\begin{align}
\tilde{\Pi}_z^{SS} - \tilde{\Pi}_x^{SS}
= \frac{2\epsilon_e \omega c}{1-\omega} +\mathcal{O}(\epsilon_e^2).
\end{align}
This is always positive, hence DISC is favoured on the ALLC-DISC edge.

With reputation perception errors, the first-order approximation in
Eq.~\eqref{eq: SI_SS_normalized_payoff} implies that an interior coexistence equilibrium emerges on the ALLC-DISC edge if
\begin{align}
\frac{b}{c}>\frac{1+\omega}{2\omega}+\frac{\epsilon_e+\epsilon_p}{\epsilon_p}.
\end{align}
If not, DISC is evolutionarily stable as long as $\omega b>c$.

\paragraph{Stern Judging (SJ).} SJ operates under the reputation assignment rule $d=(1,0,0,1)$, where cooperation with virtuous individuals and defection against malevolent individuals are both considered moral actions.
We solve the linear recursion on $G(t)$ as:
\begin{equation*}
    G(t)=\frac{\alpha(1-\beta^{t})}{1-\beta}+\beta^t,
\end{equation*}
where $\alpha=1-(1-\epsilon_e)(\upsilon_x+\upsilon_z \epsilon_p)$, $\beta=(1-\epsilon_e)(2\upsilon_x+\upsilon_z) -1$ is used to simplify expressions.

The normalised payoffs are:
\begin{subequations}
\begin{align}
\tilde{\Pi}_x^{\text{SJ}} &= (1 - \epsilon_e) \Bigg [ (1 - \epsilon_e)(1 - 2\epsilon_p) \upsilon_z b \
\bigg( \frac{2(1+\omega \beta)(\omega \alpha+1-\omega)}{\beta (1-\omega)(1 - \omega \beta)} \nonumber \\
& \quad - \frac{2 \alpha}{\beta (1 - \omega)}
-\frac{1+\omega}{1-\omega}  \bigg)  - c \frac{1+\omega}{1-\omega} \Bigg ],
\\
\tilde{\Pi}_z^{\text{SJ}} &= (1 - \epsilon_e) \Bigg [ (1 - \epsilon_e)(1 - 2\epsilon_p) \upsilon_z b \
\bigg( \frac{(1+\omega \beta)(\omega \alpha +1- \omega)}{\beta (1-\omega) (1 - \omega \beta)} - \frac{\alpha}{\beta (1 - \omega)}
-\epsilon_p \frac{1+\omega}{1-\omega}  \bigg) \nonumber \nonumber \\
& \quad - c \bigg((1-2\epsilon_p) \frac{(1+\omega \beta)(\omega \alpha +1 -\omega )}{(1-\omega) (1 - \omega \beta)}
+ (1-2\epsilon_p) \frac{\omega \alpha}{1 - \omega}
+ \epsilon_p \frac{1+ \omega}{1- \omega} \bigg)
\Bigg ].
\end{align}
\end{subequations}

When $\upsilon_y=0$,
\begin{align}
\tilde{\Pi}_z^{SJ} - \tilde{\Pi}_x^{SJ} &= (1-\epsilon_e) \Bigg[
(1-\epsilon_e)(1-2\epsilon_p)\upsilon_z b
\bigg( \frac{\alpha}{\beta (1- \omega)}
- \frac{(1+ \omega \beta)(\omega \alpha +1 - \omega)}{\beta (1-\omega)(1- \omega \beta)} \nonumber + (1-\epsilon_p)\frac{1+\omega}{1- \omega} \bigg) \nonumber \\
& \quad + c \bigg( -(1-2 \epsilon_p) \frac{\omega \alpha}{1 - \omega}
-(1-2 \epsilon_p) \frac{(1+ \omega \beta)(\omega \alpha +1 - \omega)}{(1-\omega)(1- \omega \beta)}
+ (1- \epsilon_p) \frac{1 + \omega}{1 - \omega} \bigg)
\Bigg] \nonumber \\
& \approx \frac{\upsilon_z b}{1-\omega} \frac{(-1+2\omega-\omega \upsilon_z +\omega^2 -\omega^2 \upsilon_z)\epsilon_e + (-1 + \omega \upsilon_z +\omega^2 (1-\upsilon_z))\epsilon_p}{\beta (1- \omega \beta)} \nonumber \\
& \quad + \frac{c}{1-\omega} \frac{2 \omega \epsilon_e + (1 + 3 \omega \upsilon_z -\omega^2 (1-\upsilon_z)) \epsilon_p}{1 - \omega \beta}
+ \mathcal{O}(\epsilon^2).
\end{align}

Without reputation perception errors,
\begin{align}
\tilde{\Pi}_z^{SJ} - \tilde{\Pi}_x^{SJ} &=
\frac{[-1+\omega+\omega(1+\omega)(1-\upsilon_z)] \epsilon_e}{(1-\omega)(1- \omega \beta)\beta}\upsilon_z b
+ \frac{2 \omega \epsilon_e}{(1-\omega)(1- \omega \beta)} c
+ \mathcal{O}(\epsilon_e^2).
\end{align}
For small execution error rates, the sign of this expression depends on $\omega$, $\upsilon_z$ and $b/c$. The condition $\omega < (\sqrt{2}-1)$ makes the benefit coefficient positive. Hence DISC is locally favoured on the ALLC-DISC edge under this condition.

When reputation perception errors are present, the first-order expression above can change sign along the ALLC--DISC edge. If the expression changes from positive to negative as $\upsilon_z$ increases, an interior coexistence equilibrium emerges.

\begin{figure}
    \centering
\includegraphics[width=0.85\linewidth]{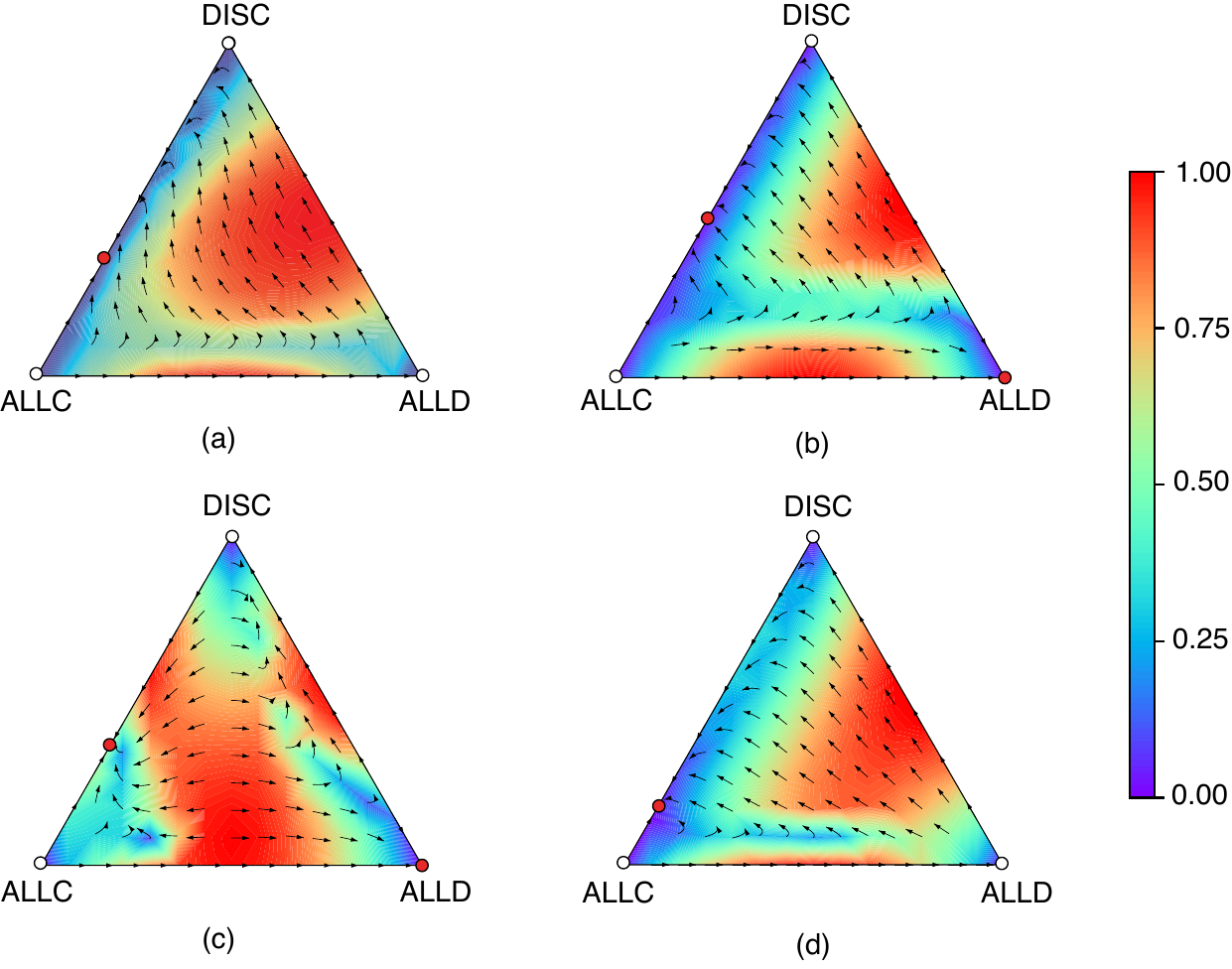}
    \caption{Evolutionary dynamics on the simplex for competing strategies with consequence reasoning under different norms. Incorporating reputation with consequence reasoning promotes attraction toward the discrimination strategy. Arrows and colour represent the direction and magnitude of evolutionary dynamics. Each corner of the simplex corresponds to a monomorphic population. Solid circles indicate stable equilibria, while open circles represent unstable equilibria. (a) Under image scoring, a stable coexistence equilibrium exists on the ALLC-DISC line. (b) Under simple standing, the DISC-DISC edge exhibits bistability with one stable coexistence equilibrium on the edge and one near the ALLD corner. (c) Under stern judging, phase portraits are qualitatively similar to simple standing. (d) Under shunning norms, both ALLC and ALLD are evolutionarily stable. For all panels, parameters are set as $b/c=10$, $\omega=0.4$, $\epsilon_e=0.01$ and $\epsilon_p=0.04$. }
    \label{fig: appendix_simplex_ode}
\end{figure}

\paragraph{Shunning (SH).} SH is defined by the reputation assignment rule $d=(1,0,0,0)$, where only cooperation with good individuals is considered good, and all other actions are bad.
Under SH norm, we solve a linear recursion on $G(t)$ given by:
\begin{equation*}
    G(t)=\beta^t,
\end{equation*}
where $\beta=(1-\epsilon_e)[\upsilon_x+(1-\epsilon_p)\upsilon_z]$ is used to simplify expressions.

The normalised payoffs are given by:
\begin{subequations}
\begin{align}
\tilde{\Pi}_x^{\text{SH}} &= (1-\epsilon_e) \Bigg [(1-\epsilon_e)(1-2\epsilon_p)\upsilon_z b \frac{1+\omega \beta}{\beta (1-\omega \beta)}
- c \frac{1+\omega}{1-\omega} \Bigg] \\
\tilde{\Pi}_z^{\text{SH}} &= (1-\epsilon_e) \Bigg [(1-\epsilon_e)(1-\epsilon_p)(1-2\epsilon_p)\upsilon_z b \frac{1+\omega \beta}{\beta (1-\omega \beta)} - c \bigg((1-2\epsilon_p)\frac{1+\omega \beta}{1-\omega \beta}
+ \epsilon_p \frac{1+\omega}{1-\omega} \bigg) \Bigg].
\end{align}
\end{subequations}

When $\upsilon_y=0$,
\begin{align}
\tilde{\Pi}_z^{SH} - \tilde{\Pi}_x^{SH} &= (1-\epsilon_e)
\Bigg[-(1-\epsilon_e)(1-2\epsilon_p)\epsilon_p \upsilon_z b \frac{1+ \omega \beta}{\beta (1- \omega \beta)} \nonumber \nonumber \\
& \quad - c \bigg( (1-2\epsilon_p)\frac{1+ \omega \beta}{1- \omega \beta}-(1-\epsilon_p)\frac{1+\omega}{1- \omega} \bigg) \Bigg]
\nonumber \\
&\approx -\epsilon_p \upsilon_z b \frac{1+ \omega}{1- \omega}
+c \bigg[ \epsilon_p \frac{1+ \omega}{1- \omega}+\frac{2 \omega(\epsilon_e + \epsilon_p \upsilon_z)}{(1-\omega)^2} \bigg]
+\mathcal{O}(\epsilon^2).
\end{align}

Without reputation perception errors,  this becomes
\begin{align}
\tilde{\Pi}_z^{SH} - \tilde{\Pi}_x^{SH} &=
c \frac{2 \omega \epsilon_e }{(1-\omega)^2} +\mathcal{O}(\epsilon_e^2).
\end{align}

This keeps positive for $\epsilon_e>0$, $c>0$ and $0<\omega<1$, so DISC is favoured on the ALLC-DISC edge.

With reputation perception errors, the first-order approximation above implies that an interior coexistence equilibrium emerges on the ALLC--DISC edge if
\begin{align}
\frac{b}{c}>1+\frac{2 \omega(\epsilon_e+\epsilon_p)}{\epsilon_p(1+\omega)(1- \omega)}.
\end{align}

When this condition is not satisfied, DISC remains favoured on the ALLC--DISC edge. In the full strategy simplex, DISC is evolutionarily stable against ALLD when $\omega b>c$.

\begin{figure}
    \centering
    \includegraphics[width=0.85\linewidth]{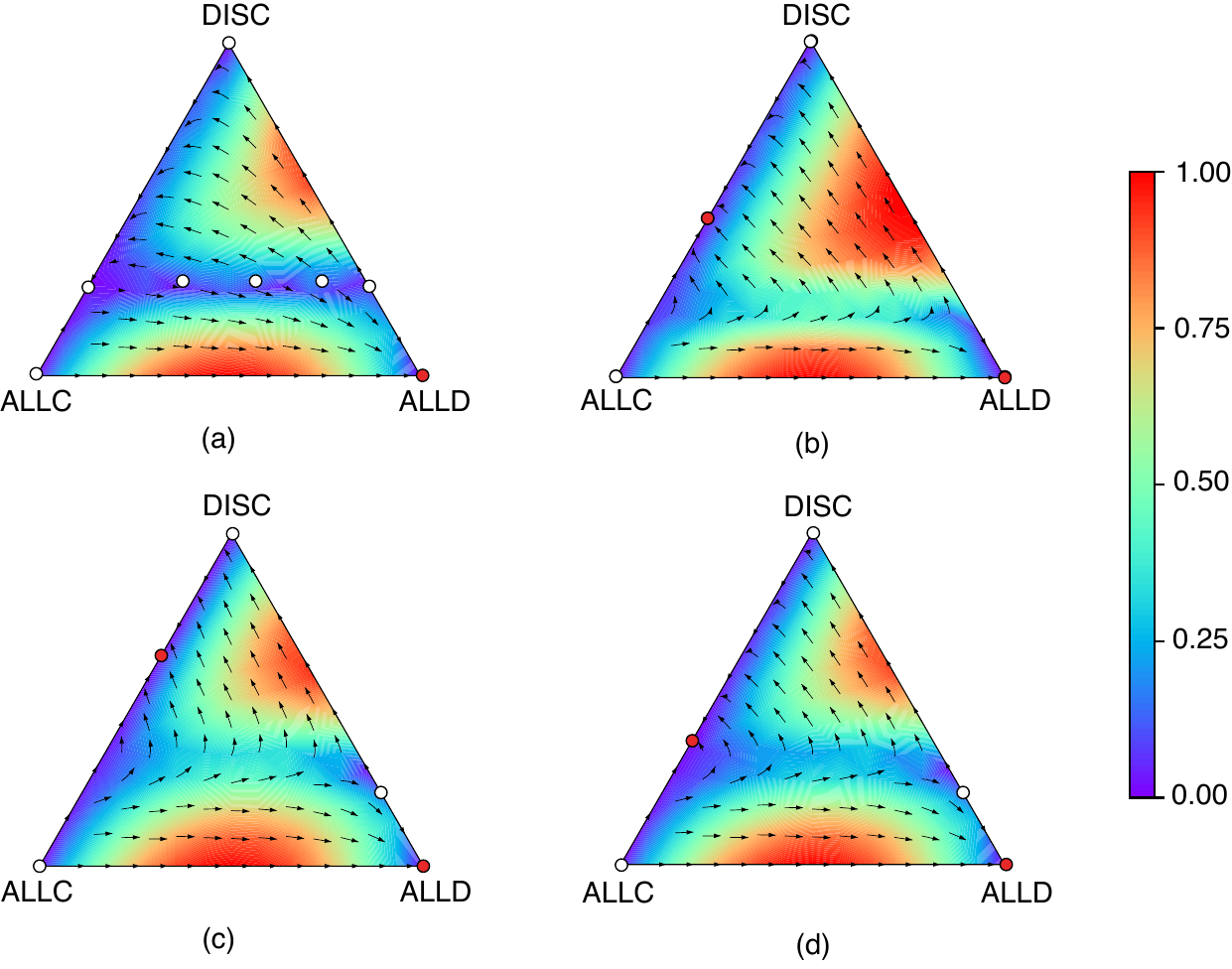}
    \caption{Replicated baseline results for evolutionary dynamics on the simplex for competing strategies under different norms. The corresponding normalised payoffs under each norm are obtained from \citet{ohtsuki2007global}. In the presence of execution and perception errors, there is always a stable equilibrium point with the ALLD strategy under (a) image scoring, (b) simple standing, (c) stern judging, and (d) shunning. Parameters are set as $b/c=10$, $\omega=0.4$, $\epsilon_e=0.01$ and $\epsilon_p=0.04$. }
    \label{fig: appendix_simplex_ode_baseline}
\end{figure}

\subsubsection{Numerical Results}
Utilising these normalised payoff expressions, we analyse the phase portrait of evolutionary dynamics where three strategies, namely ALLC, ALLD, and DISC, coexist under execution and reputation perception errors under the four social norms described above. As shown in Fig.~\ref{fig: appendix_simplex_ode}, the incorporation of consequence-aware reasoning based on social norm assignment creates a substantial basin of attraction for the cooperative strategy. To better illustrate the improvement of our method, we additionally replicate the results from \citet{ohtsuki2007global} as the baseline comparison in Fig.~\ref{fig: appendix_simplex_ode_baseline}. The capacity for individuals to anticipate future outcomes before acting generates more effective reputation-based behaviour, wherein good reputations are systematically rewarded. Consequently, although defection may yield superior immediate payoffs compared to the other two strategies, the stable discriminator emerges as evolutionarily favoured in dynamic settings due to its long-term strategic advantages.

\section{Implementation Details}

The LERC framework employs PPO as the underlying optimisation algorithm with a dual-policy architecture that entangles learning between two components: a behaviour policy that incorporates consequence reasoning by predicting opponents' future behaviours and computing augmented Q-values, and an evaluation policy that leverages social relationship inference to adjust reputation assignment. Algorithm~\ref{alg: lerc} in the main text gives the training loop and the two policy updates. It abbreviates two implementation details given below. Each policy has its own buffer, and the intervals $U_\theta$ and $U_\eta$ change during training. In the following sections, we detail the environments used in the main text and the computational resources, hyperparameters, and network architectures employed during training.

\subsection{Environment Setup}
\label{sec: SI_environment_setup}
This section provides more details on each experimental setup augmented with reputation assignment.

{\textbf{Matrix Game}.} The matrix game constitutes a general experimental architecture within which various strategic dilemmas, including Prisoner's Dilemma (PD), Stag Hunt (SHG), and Snowdrift Game (SG) can be implemented. A specific dilemma type can be instantiated through the appropriate calibration of the temptation value $T$ and sucker payoff $S$. To incorporate reputation dynamics, we structure agents' decision-making into two distinct phases. In the first phase, each agent chooses whether to cooperate based solely on private reputation values that the agent maintains for itself and its paired interaction partner. Following the interaction, agents enter the second phase wherein they update reputation assessments for all agents in the population based on observed actions between interacting pairs and their existing reputation beliefs. This design ensures that only agent actions are observable, while reputation information remains privately held by each individual agent. Training is conducted with 16 agents over 312,500 episodes, each comprising 16 steps, yielding a total of 5 million time-steps per run. Herein, matrix games can be considered as a special case of two-player Markov games. Under the joint policy $\bm{\pi}=(\pi^i,\pi^j)$, the four relevant payoffs in Tab.~\ref{table:matrix_payoff} can be generalised as state-dependent returns that characterise the underlying dilemma:
\begin{subequations}\label{eq: SI_ssd_equations}
\begin{align}
    R(s) &\coloneqq V^i_{\pi^i_C,\pi^j_C}(s) = V^j_{\pi^i_C,\pi^j_C}(s) \label{eq:payoffs:R}, \\
    P(s) &\coloneqq V^i_{\pi^i_D,\pi^j_D}(s) = V^j_{\pi^i_D,\pi^j_D}(s) \label{eq:payoffs:P}, \\
    T(s) &\coloneqq V^i_{\pi^i_D,\pi^j_C}(s) = V^j_{\pi^i_C,\pi^j_D}(s) \label{eq:payoffs:T}, \\
    S(s) &\coloneqq V^i_{\pi^i_C,\pi^j_D}(s) = V^j_{\pi^i_D,\pi^j_C}(s) \label{eq:payoffs:S},
\end{align}
\end{subequations}
where $\pi_C$ and $\pi_D$ are policies choosing cooperation and defection as described above. We say that the Markov game $\mathcal{M}$ represents a SSD if the resulting payoff values $R(s)$, $P(s)$, $T(s)$, $S(s)$ satisfy the inequalities characterising one of the dilemma types in Tab.~\ref{table: SI_social_dilemma_type}.

\textbf{Coin Game}. The coin game extends the matrix game into a higher-dimensional environment, wherein agents now operate within a $3\times 3$ grid map~\cite{lerer2017maintaining}. Action space is defined as $\mathcal{A}=\{\text{up,down,left,right,stay}\}$. The observation channels include positional information for each agent and distinctly coloured coins distributed throughout the environment. In addition to binary tensors to indicate agent locations, we substitute private reputation values from the perspective of the observing agent. Agents earn rewards by collecting their designated coin colours. When two agents simultaneously occupy the same coin location, both agents collect the coin. Cooperative agents restrict themselves to collecting only their designated colour, whereas self-interested agents tend to greedily collect all coins regardless of colour assignment. Consistent with the matrix game setup, LERC agents perform an additional reputation evaluation phase by observing positional information and subsequent actions for each agent in the environment. Training in the coin game is conducted over 625,000 episodes, each comprising 32 steps, with a total of 20 million time-steps per run.

\textbf{Commons Harvest Open}. The Commons Harvest Open environment is a testbed from Melting Pot 2.0~\cite{agapiou2022melting}, which extends the evaluation to a spatially and temporally complex common goods game. Seven agents coexist on an open grid map where apple resources are spatially distributed. Each agent receives a reward of $+1$ for consuming an apple. Consumed apples regrow stochastically at rates depending on the number of remaining apples. If all apples within a local patch are consumed, that patch is irrevocably depleted, giving rise to a tragedy of the commons. The agent action space includes movement, rotation, zapping, and staying, and each agent observes an $11\times11$ egocentric window. LERC agents additionally substitute agent identity channels with private reputation values. Training is conducted over 20 million time-steps of 512 steps per episode.

\subsection{Training Details}
\label{sec: SI_training_details}
The training details cover four aspects:

 \textbf{Experiments Compute Resources}. All experiments were conducted on a distributed computing cluster with training parallelised across 5-20 nodes. Each node contained dual 16-core Intel Skylake Gold 6130 CPUs, 192GB RAM, and Mellanox ConnectX-5 InfiniBand interconnect. For GPU-accelerated experiments, nodes were equipped with $4 \times$ NVIDIA HGX A100 GPUs and 80GB global memory per card. Training employed data-parallel distribution with parameter synchronisation across nodes, allocating 8 CPU cores per parameter worker. The setup enabled concurrent execution of 20-80 experiments, with typical runtime requirements of 0.8 days for matrix game and 3-4 days for coin game and Melting Pot 2.0 commons harvest open environments. We note that adopting JAX-based environment suites such as SocialJAX~\cite{guo2025socialjax} could substantially reduce wall-clock training time, and we leave this migration to future work. The runtimes above refer to single training runs. Including hyperparameter sweeps and debugging iterations, total compute consumed over the project was approximately twice that of the reported runs.

\textbf{Network Architecture}. The LERC framework employs a dual-policy architecture, wherein both behaviour and evaluation policies utilise actor-critic networks with distinct functional roles. Each policy's actor-critic pair consists of a state encoder followed by fully connected layers, with the actor network outputting a probability distribution over the action space and the critic network producing scalar value estimates. The architectural design adapts to environmental complexity: for matrix games, the networks directly process low-dimensional vector observations, whereas for coin games, high-dimensional spatial observations necessitate preliminary feature extraction through convolutional neural networks augmented with gated recurrent units (GRU). In both the behaviour and evaluation policies, the critic networks augment their input representations with the actions of the agents in view, allowing value estimation that accounts for their simultaneous decisions. The architectural specifications, including layer dimensions and hyperparameters for both policy networks, are presented in Tab.~\ref{table:SI_network_architecture}.

\begin{table}[h]
\centering
\caption{Network architecture parameters}\label{table:SI_network_architecture}
\begin{tabular}{@{}lccc@{}}
\toprule
Hyperparameter & Matrix Games & Coin Game & Commons Harvest Open \\
\midrule
\textbf{Behaviour Policy} & & & \\
Number of Linear Layers & 2 & 2 & 2 \\
Size of Linear Layers & 16 & 16 & 32 \\
Feature Extractor & FlattenExtractor & CnnGRUExtractor & CnnGRUExtractor \\
Number of Convolutional Layers & -- & 2 & 2 \\
Convolutional Kernel Size & -- & 3, 1 & 3, 1 \\
Number of GRUs & -- & 1 & 1 \\
Size of GRUs & -- & 16 & 32 \\
\midrule
\textbf{Evaluation Policy} & & & \\
Attention Heads & 4 & 4 & 4 \\
Embedding Dimension & 16 & 16 & 32 \\
Query/Key/Value Dimension & 16 & 16 & 32 \\
Latent Dimension & 16 & 16 & 32 \\
Number of Linear Layers & 2 & 2 & 2 \\
Feature Extractor & IdentityExtractor & CnnGRUExtractor & CnnGRUExtractor \\
\bottomrule
\end{tabular}
\end{table}

\textbf{Policy Optimization}. The LERC framework employs Proximal Policy Optimization (PPO) as its underlying learning algorithm for both the behaviour and evaluation policies~\cite{schulman2017proximal}. The PPO objective is augmented with Generalized Advantage Estimation (GAE) to reduce variance in policy gradient estimates. Initially, both the behaviour and evaluation policies are trained with equal frequency, allowing them to develop foundational strategies in tandem. As training progresses, the behaviour policy's training frequency gradually increases while that of the evaluation policy decreases. This asymmetric training schedule reflects the hierarchical nature of the LERC so that the evaluation policy establishes stable reputation assessments early in training, while the behaviour policy requires continuous adaptation to exploit the evolving reputation landscape. Both policies optimise their respective objectives using the Adam optimiser with separate learning rates, while entropy regularisation encourages sufficient exploration throughout training. The key training hyperparameters, including PPO-specific settings and optimisation details, are summarised in Tab.~\ref{table:SI_training_params}.

\begin{table}[h]
\centering
\caption{Key training hyperparameters}\label{table:SI_training_params}
\begin{tabular}{@{}lccc@{}}
\toprule
Hyperparameter & Matrix Games & Coin Game & Commons Harvest Open \\
\midrule
\textbf{Environment Settings} & & & \\
\quad Episode Length & 16 & 32 & 512 \\
\quad Total Training Steps & $5 \times 10^{6}$ & $20 \times 10^{6}$ & $20 \times 10^{6}$ \\
\midrule
\textbf{Learning Rates} & & & \\
\quad Action Policy & 0.001 & 0.001 & 0.0003 \\
\quad Evaluation Policy & 0.001 & 0.001 & 0.0003 \\
\midrule
\textbf{PPO Parameters} & & & \\
\quad Update Epochs (Action) & 4 & 4 & 3 \\
\quad Update Epochs (Evaluation) & 1 & 4 & 3 \\
\quad Clip Range ($\epsilon$) & 0.2 & 0.2 & 0.2 \\
\quad Discount Factor ($\gamma$) & 0.99 & 0.99 & 0.99 \\
\quad GAE Lambda ($\lambda$) & 0.95 & 0.95 & 0.95 \\
\midrule
\textbf{Regularisation} & & & \\
\quad Entropy Coefficient (Action) & 0.05 & 0.01 & 0.01 \\
\quad Entropy Coefficient (Evaluation) & 0.05 & 0.01 &  0.01 \\
\bottomrule
\end{tabular}
\end{table}

\textbf{Training and Execution Cost}. Training LERC costs more than the single additional forward pass required at execution. Each update optimises two actor-critic pairs, so a second buffer is maintained and a second PPO update is performed over the evaluation policy, whose encoder contains a multi-head attention block over observed neighbours. The consequence value further requires a surrogate rollout at each step: $\pi_{\eta^i}$ produces the anticipated reputation update and $\pi_{\theta^i}$ is queried once for every agent in $\{i\}\cup\mathcal{I}_i(t)$ to obtain the predicted actions. Per-step training cost therefore scales with the number of observed neighbours and is not constant in the population size. Timing each training component with 16 agents on the same Harvest map raises the cost per environment step $3.7$-fold, of which $2.3$ comes from the population and $1.6$ from the denser neighbourhood. Tab.~\ref{table:SI_compute_cost} reports wall-clock time per run under identical hardware and step budgets. LERC requires $2.6\times$ the training time of IPPO in the coin game and $3.2\times$ in Commons Harvest Open. This places it above the reward-shaping baselines LR2 and AdAlign in both environments and above LOLA in the coin game, where the second-order correction differentiates through the opponent update. COMA and LOLA are not trained in Commons Harvest Open, so those entries are left blank. We regard the training overhead as the principal practical cost of the framework, and it buys a qualitative change in outcome. LOLA trains at a comparable $2.4\times$ and still fails to reach mutual cooperation in the coin game, whereas LERC attains a self-play reward of around 7.7 (Fig.~\ref{fig: appendix_coingame_full_league_results}). At execution the position reverses, since $Q_{\text{cons}}$ is not invoked at action selection and each agent performs a single additional forward pass through $\pi_{\eta^i}$ to maintain reputations, leaving throughput within $13\%$ of IPPO.

\begin{table}[h]
\centering
\caption{Training and execution cost under identical hardware and step budgets.
Wall-clock times are per run, averaged over 12 seeds. Execution throughput is
reported relative to IPPO in the coin game. COMA and LOLA are not evaluated in
Commons Harvest Open, since their formulations assume a shared team return and a
single opponent respectively.}\label{table:SI_compute_cost}
\begin{tabular}{@{}lccccc@{}}
\toprule
Method & Coin (h) & Rel. & Harvest (h) & Rel. & Exec. \\
\midrule
IPPO    & 32 & 1.00 & 29 & 1.00 & 1.00 \\
AdAlign & 38 & 1.19 & 37 & 1.28 & 1.00 \\
COMA    & 42 & 1.31 & -- & -- & 1.00 \\
LR2     & 54 & 1.69 & 57 & 1.97 & 0.90 \\
LOLA    & 77 & 2.41 & -- & -- & 1.00 \\
LERC    & 84 & 2.63 & 94 & 3.24 & 0.87 \\
\bottomrule
\end{tabular}
\end{table}

\subsection{Baseline Methods}
\label{sec: SI_baseline_methods}
We evaluate the performance by comparing LERC against the following baseline:

\textbf{Independent Proximal Policy Optimization (IPPO)}: A widely used gradient-based method where each agent independently optimises its policy using a clipped surrogate objective to ensure stable updates. The learning loss is defined as:
\begin{equation*}
    \mathcal{L}(\theta) = \mathbb{E}_t \left[ \min \left( r_t(\theta) \hat{A}_t, \;\text{clip}\left(r_t(\theta), 1 - \epsilon, 1 + \epsilon\right) \hat{A}_t \right) \right].
\end{equation*}

\textbf{Counterfactual Multi-Agent Policy Gradients (COMA)}: A centralised critic-based actor–critic method, using a counterfactual baseline to isolate individual contribution to the global reward. Its advantage has the form of Eq.~\eqref{eq: social_relationship} with the agent's own action marginalised under a shared return.

\textbf{Learning with Opponent-Learning Awareness (LOLA)}: Each agent accounts for how its policy updates influence the future learning of others~\cite{foerster2017learning}. It anticipates opponents' gradient steps and updates parameters as:
\begin{equation*}
    \Delta \theta_i = \alpha \left(
    \nabla_{\theta_i} V_i(\theta_i, \theta_j)
    + \beta \nabla_{\theta_j} V_i(\theta_i, \theta_j) \nabla_{\theta_i}\nabla_{\theta_j} V_j(\theta_i, \theta_j)
    \right),
\end{equation*}
where the second-order term reflects how agent $i$'s update affects agent $j$'s subsequent learning step.

\textbf{Advantage Alignment (AdAlign)}. A recent policy optimisation method that shapes policy gradients by aligning the advantages of interacting agents~\cite{duque2025advantage}. AdAlign augments the standard advantage with an alignment correction that couples each agent's update to the opponent's current outcome. For agent $i$ interacting with agent $j$, the modified advantage is:
\begin{equation*}
A_i^{*}(s_t, a_t) = A_i(s_t, a_t) + \beta\gamma \left(\sum_{k<t} \gamma^{t-k} A_i(s_k, a_k)\right) A_j(s_t, a_t),
\end{equation*}
where $\beta$ weights the alignment correction and $\gamma$ is the discount factor. When past interaction with the opponent has been beneficial, the correction raises the probability of actions that also benefit the opponent and lowers the probability of actions that hurt the opponent.

\textbf{Learning with Reputation Reward (LR2)}: A reputation learning method where each agent learns to assign reputations to neighbours from local interactions~\cite{ren2025bottom}. Its core mechanism uses neighbour-assigned reputation as an auxiliary reward-shaping signal, weighting environmental payoffs by the aggregated reputation assigned to the acting agent:
\begin{equation*}
r^{i}(s_t, a_t, \eta^{-i}) \coloneqq \beta\, r^{i,\text{env}}(s_t, a_t) + P^{i}_{t}(1-\beta)\, r^{i,\text{env}}(s_t, a_t),
\end{equation*}
where $P^{i}_{t}$ is the running-average reputation of agent $i$ aggregated from neighbour evaluations, $\beta$ balances environmental and reputation-weighted rewards, and $\eta^{-i}$ denotes the evaluation policies of neighbouring agents. Unlike LERC, LR2 uses reputation to directly reshape rewards rather than as an intermediate social-evaluative state for consequence-aware prediction of future responses; it also does not couple evaluation learning to a counterfactual interaction measure.

\subsection{Relation to Existing Methods}
\label{sec: SI_relation_to_existing}
LERC reuses two familiar devices, an action marginalisation and a one-step look-ahead, and applies both to quantities the originating methods do not define. Tab.~\ref{table:SI_method_comparison} summarises the assumptions each method makes.

\begin{table}[h]
\centering
\small
\setlength{\tabcolsep}{3pt}
\caption{Design assumptions of LERC and the closest baselines. ``Access'' lists what a learner needs beyond its own observation during training.}
\label{table:SI_method_comparison}
\begin{tabular}{@{}lllll@{}}
\toprule
Method & Reward & Access & Anticipation & Reputation \\
\midrule
COMA    & shared     & joint action, state   & none               & none \\
LOLA    & individual & opponent parameters   & opponent update    & none \\
AdAlign & individual & opponent advantage    & none               & none \\
LR2     & individual & neighbour assessments & none               & reward weight \\
LERC    & individual & neighbour observations, actions & response of others & internal state \\
\bottomrule
\end{tabular}
\end{table}

\textbf{Counterfactual reasoning under individual rewards}. COMA marginalises the ego agent's own action from a centralised critic trained on a reward every agent shares, so the resulting advantage measures how much agent $i$ contributed to the team return. Mixed-motive settings define no such return. Eq.~\eqref{eq: social_relationship} marginalises the action of the observed agent $j$ from agent $i$'s own value, so the quantity measures the effect of $j$ on $i$ and not the effect of $i$ on a collective. The reversal is what makes the term usable as an evaluation signal, since an agent that improves the outcomes of those who observe it acquires a good reputation, which is the information indirect reciprocity requires. The two constructions coincide only in the degenerate case where all agents receive identical rewards.

\textbf{Anticipation without opponent parameters}. LOLA differentiates through the learning step of one opponent and needs that opponent's parameters or a behavioural estimate of them. The derivation assumes two agents, so in larger populations each learner shapes one sampled partner per update and the correction covers a shrinking share of its interactions. LERC anticipates behaviour and not parameter updates. $Q_{\text{cons}}$ predicts how observable agents will assess the current action and respond on the following step, using the ego agent's own policies as surrogates, so population size enters only through the size of the local interaction set.

\textbf{Reputation as state and not as reward}. LR2 learns bottom-up reputation assignment and multiplies the environmental reward by the assigned value, so reputation acts on behaviour only through payoffs already received. It was proposed for lattice populations playing pairwise one-shot matrix games, and its evaluation reward compares an agent against the average of its neighbours. LERC keeps the assignment produced by $\pi_{\eta^i}$ inside the state entering $Q_{\text{cons}}$, so an agent can weigh the reputational consequence of an action before taking it. This property is what carries reputation into spatiotemporally extended settings, where the payoff consequences of an action are separated from it in time and cannot be recovered from a scalar weight on the immediate reward.

\textbf{Scope of the reported comparisons}. The two properties above set the range over which each baseline remains meaningful. COMA is evaluated in the matrix and coin games, where the joint-action critic remains tractable, and it is not extended to the seven-agent Commons Harvest Open substrate, where the shared return its advantage estimates does not exist. LOLA is evaluated over the same settings, since its derivation covers two agents and the multi-agent coin variants already require each learner to shape one sampled partner per update. Reporting either method on Commons Harvest Open would measure a formulation applied outside the setting it was derived for and would not support a claim about the underlying idea.

\section{Additional Results}
This section presents supplementary experiments that extend and validate the findings reported in the main text. We provide detailed analyses across multiple experimental settings to demonstrate the robustness and generalizability of our LERC framework, including evaluations on different game configurations, complex interaction scenarios and systematic component ablations.

\subsection{Extended Matrix-Game Results}

\subsubsection{Robustness of LERC Across Different Dilemmas} \label{sec: SI_different_dilemmas}

\begin{table}[!t]
    \centering
    \renewcommand{\arraystretch}{1.2}
    \caption{Characterisation of social dilemmas}
    \label{table: SI_social_dilemma_type}
    \small
    \begin{tabular}{lcc}
        \hline
        Social Dilemma & Abbr. & Payoff Conditions \\
        \hline
        Snowdrift & SG & $T>1>S>0$ \\
        Stag Hunt & SHG & $1>T>0>S$ \\
        Prisoner's Dilemma & PD & $T>1>0>S$, $2>T+S$ \\
        \hline
    \end{tabular}
\end{table}

In matrix games, the dilemma type can be adjusted by modifying the reward parameters in Tab.~\ref{table:matrix_payoff}. In Tab.~\ref{table: SI_social_dilemma_type}, we summarise the relationship between action payoffs and dilemma types. While mutual cooperation yields the highest collective payoff across all scenarios, each dilemma presents distinct strategic tensions. In the SG setting, defection is individually advantageous when paired with a cooperator. The SHG features a coordination problem where cooperation is optimal only if reciprocated by the opponent. The PD case poses the greatest challenge for cooperative emergence, as defection is a dominant strategy regardless of the opponent's action.

\begin{table}[htbp]
\centering
\footnotesize
\caption{Performance comparison across different game configurations}
\label{table: SI_matrix_performance_comparison}
\resizebox{\textwidth}{!}{%
\begin{tabular}{@{}lcccccc@{}}
\toprule
& \multicolumn{2}{c}{\textbf{Prisoner Dilemma}} & \multicolumn{2}{c}{\textbf{Snowdrift}} & \multicolumn{2}{c}{\textbf{Stag Hunt}} \\
\cmidrule(lr){2-3} \cmidrule(lr){4-5} \cmidrule(lr){6-7}
Algorithm & (1.2,-0.2) & (1.4,-0.4) & (1.2,0.2) & (1.4,0.4) & (0.8,-0.2) & (0.6,-0.4) \\
\midrule
\textbf{LERC} & 0.638\scriptsize{$\pm$0.177} & 0.387\scriptsize{$\pm$0.089} & 0.546\scriptsize{$\pm$0.041} & 0.555\scriptsize{$\pm$0.028} & 0.999\scriptsize{$\pm$0.001} & 0.403\scriptsize{$\pm$0.376} \\
IPPO & 0.173\scriptsize{$\pm$0.005} & 0.159\scriptsize{$\pm$0.039} & 0.335\scriptsize{$\pm$0.046} & 0.378\scriptsize{$\pm$0.062} & 0.271\scriptsize{$\pm$0.295} & 0.198\scriptsize{$\pm$0.054} \\
RL-IS & 0.418\scriptsize{$\pm$0.166} & 0.201\scriptsize{$\pm$0.069} & 0.674\scriptsize{$\pm$0.224} & 0.531\scriptsize{$\pm$0.030} & 1.000\scriptsize{$\pm$0.000} & 0.797\scriptsize{$\pm$0.335} \\
RL-SS & 0.787\scriptsize{$\pm$0.080} & 0.491\scriptsize{$\pm$0.120} & 0.519\scriptsize{$\pm$0.044} & 0.543\scriptsize{$\pm$0.025} & 0.976\scriptsize{$\pm$0.067} & 0.274\scriptsize{$\pm$0.043} \\
RL-SJ & 0.501\scriptsize{$\pm$0.213} & 0.393\scriptsize{$\pm$0.119} & 0.901\scriptsize{$\pm$0.070} & 0.910\scriptsize{$\pm$0.048} & 0.738\scriptsize{$\pm$0.168} & 0.387\scriptsize{$\pm$0.185} \\
RL-SH & 0.502\scriptsize{$\pm$0.031} & 0.321\scriptsize{$\pm$0.197} & 0.574\scriptsize{$\pm$0.003} & 0.562\scriptsize{$\pm$0.004} & 0.981\scriptsize{$\pm$0.039} & 0.151\scriptsize{$\pm$0.345} \\
\bottomrule
\end{tabular}%
}
\end{table}

\begin{table}[htbp]
\centering
\footnotesize
\caption{Comparison of pairwise and group interactions in the matrix game}
\label{table:SI_comparison_pairwise_group}
\resizebox{0.9\textwidth}{!}{%
\begin{tabular}{@{}lcccc@{}}
\toprule
& \multicolumn{2}{c}{\textbf{Pairwise Interaction}} & \multicolumn{2}{c}{\textbf{Group Interaction}} \\
\cmidrule(lr){2-3} \cmidrule(lr){4-5}
Metric/ Payoff Combination & LERC & CR-IM & LERC(N2) & CR-IM(N2) \\
\midrule
\textbf{Cooperation Level} & & & & \\
\quad (1.0,0.0) & \textbf{0.889}\scriptsize{$\pm$0.087} & 0.887\scriptsize{$\pm$0.051} & \textbf{0.681}\scriptsize{$\pm$0.059} & 0.652\scriptsize{$\pm$0.024} \\
\quad (1.1,-0.1) & 0.758\scriptsize{$\pm$0.146} & \textbf{0.771}\scriptsize{$\pm$0.174} & \textbf{0.355}\scriptsize{$\pm$0.029} & 0.157\scriptsize{$\pm$0.160} \\
\midrule
\textbf{Cooperation Reputation} & & & & \\
\quad (1.0,0.0) & \textbf{0.805}\scriptsize{$\pm$0.056} & 0.803\scriptsize{$\pm$0.124} & \textbf{0.631}\scriptsize{$\pm$0.075} & 0.597\scriptsize{$\pm$0.041} \\
\quad (1.1,-0.1) & \textbf{0.805}\scriptsize{$\pm$0.102} & 0.799\scriptsize{$\pm$0.090} & \textbf{0.738}\scriptsize{$\pm$0.027} & 0.705\scriptsize{$\pm$0.155} \\
\midrule
\textbf{Defection Reputation} & & & & \\
\quad (1.0,0.0) & \textbf{0.504}\scriptsize{$\pm$0.134} & 0.428\scriptsize{$\pm$0.145} & 0.296\scriptsize{$\pm$0.024} & \textbf{0.307}\scriptsize{$\pm$0.029} \\
\quad (1.1,-0.1) & \textbf{0.478}\scriptsize{$\pm$0.199} & 0.443\scriptsize{$\pm$0.166} & \textbf{0.418}\scriptsize{$\pm$0.034} & 0.316\scriptsize{$\pm$0.162} \\
\midrule
\textbf{Cooperation-Based Reputation} & & & & \\
\quad (1.0,0.0) & \textbf{0.822}\scriptsize{$\pm$0.046} & 0.800\scriptsize{$\pm$0.124} & \textbf{0.646}\scriptsize{$\pm$0.070} & 0.597\scriptsize{$\pm$0.047} \\
\quad (1.1,-0.1) & 0.797\scriptsize{$\pm$0.131} & \textbf{0.830}\scriptsize{$\pm$0.106} & \textbf{0.718}\scriptsize{$\pm$0.026} & 0.460\scriptsize{$\pm$0.243} \\
\midrule
\textbf{Defection-Based Reputation} & & & & \\
\quad (1.0,0.0) & 0.186\scriptsize{$\pm$0.125} & 0.240\scriptsize{$\pm$0.255} & \textbf{0.398}\scriptsize{$\pm$0.067} & 0.397\scriptsize{$\pm$0.050} \\
\quad (1.1,-0.1) & 0.422\scriptsize{$\pm$0.193} & 0.233\scriptsize{$\pm$0.101} & \textbf{0.501}\scriptsize{$\pm$0.021} & 0.341\scriptsize{$\pm$0.194} \\
\bottomrule
\end{tabular}%
}
\end{table}

To assess the generalizability, we conducted additional experiments on the SG and SHG settings, examining two cases for each dilemma representing weak and strong dilemma intensities. We evaluated LERC against several baseline approaches, including the standard IPPO method and RL agents trained with fixed social norms: Image Scoring (RL-IS), Simple Standing (RL-SS), Stern Judging (RL-SJ), and Shunning (RL-SH), following similar analytical practices employed in the main text. As presented in Tab.~\ref{table: SI_matrix_performance_comparison}, the results reveal two important patterns. First, LERC consistently outperforms the IPPO baseline across all tested scenarios, demonstrating its robustness across different types of social dilemmas. Second, while fixed norm settings can achieve higher cooperation levels in specific dilemmas, they lack generalizability across different game contexts. For instance, agents trained with RL-SS outperform LERC agents in Prisoner's Dilemma scenarios but fail in Stag Hunt scenarios when dilemma strength is high. These findings indicate that LERC provides more robust and generalizable support in guiding agents toward prosocial behaviour.

\subsubsection{Cooperation Beyond Pairwise Interactions} \label{sec: SI_group_interaction}
While the main text demonstrates the effectiveness of LERC in matrix games with pairwise agent interactions, it remains unclear whether these benefits extend to more complex interaction scenarios. To address this, we conduct supplementary experiments examining LERC's capacity to promote cooperation under group interactions, where each agent simultaneously faces multiple opponents and must decide whether to cooperate with each opponent individually. This setting introduces additional complexity for reputation assignment, as agents must evaluate others using the complete interaction context instead of relying on single dyadic interaction histories. In Tab.~\ref{table:SI_comparison_pairwise_group}, we report the comparative performance of LERC and its ablation version CR-IM (which replaces the attention head with standard pooling) in two social dilemma scenarios with T-S payoff combinations of $(1.0, 0.0)$ and $(1.1, -0.1)$ under both pairwise interactions and group interactions where each agent simultaneously interacts with two opponents (N2). The results demonstrate that as dilemma intensity increases, LERC's attention mechanism enables agents to behave more discriminatingly by promoting cooperation with higher-reputation opponents. Consequently, LERC agents maintain higher cooperation levels in group interaction settings compared to the CR-IM ablation baseline.

\subsubsection{Robustness to Reputation Sensitivity}
\label{sec: SI_k_sensitivity}

\begin{figure}[!t]
    \centering
    \includegraphics[width=0.4\linewidth]{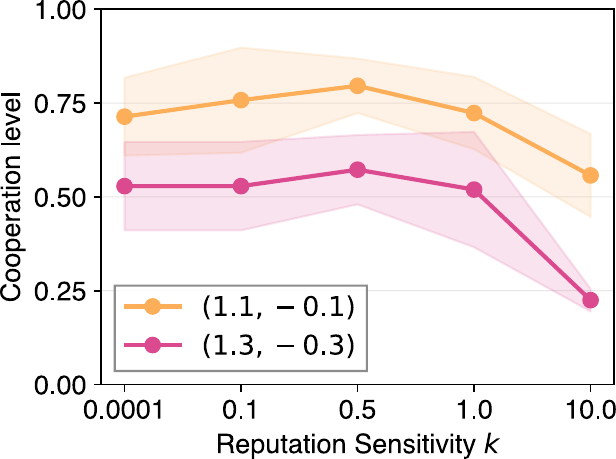}
    \caption{Performance under reputation sensitivities. Shaded regions are 95\% confidence intervals across seeds.}
    \label{fig: appendix_k_sensitivity}
\end{figure}

In the main text, we set reputation sensitivity $k=0.1$. Recall that $k$ governs the sharpness of the tanh modulator in the evaluation reward (Eq.~\eqref{eq:eval_reward}), where smaller values produce a near-binary signal that sharply distinguishes positive from negative reputations, while larger values yield a smoother, more graded response. Fig.~\ref{fig: appendix_k_sensitivity} reports the cooperation level of LERC across five values of $k \in \{0.0001, 0.1, 0.5, 1.0, 10.0\}$ under two payoff configuration settings in the matrix game. As shown, cooperation remains stable across most settings, spanning four orders of magnitude. However, performance degrades at $k=10$, where the tanh modulator approaches linearity and the evaluation signal becomes too diffuse to discriminate cooperators from defectors. Additionally, the milder dilemma setting $(1.1, -0.1)$ is more tolerant of large $k$ compared to the harsher setting $(1.3, -0.3)$. These results confirm that LERC is not sensitive to $k$ within a broad operating range, providing robustness support for the reputation-based evaluation.

\begin{figure*}[!t]
\centering
\includegraphics[width=0.75\linewidth]{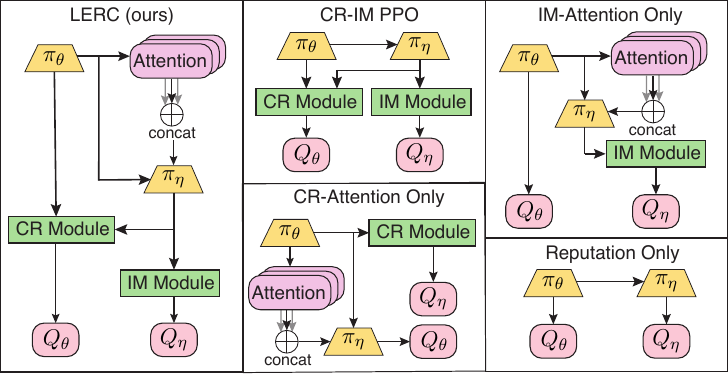}
\caption{Training scheme and ablation design for LERC. Each variant systematically removes a key component to isolate its contribution. CR keeps only the consequence module with IM disabled, IM keeps only the interaction measure with the consequence module disabled, CR-IM retains both modules and replaces the attention head with standard pooling, and Repu uses only raw reputation without evaluation from the LERC component.}
\label{fig: appendix_ablation_training_scheme}
\end{figure*}

\subsubsection{Component Contributions in LERC}
\label{sec: SI_matrix_ablation}

\begin{figure}[!t]
    \centering
    \includegraphics[width=0.92\linewidth]{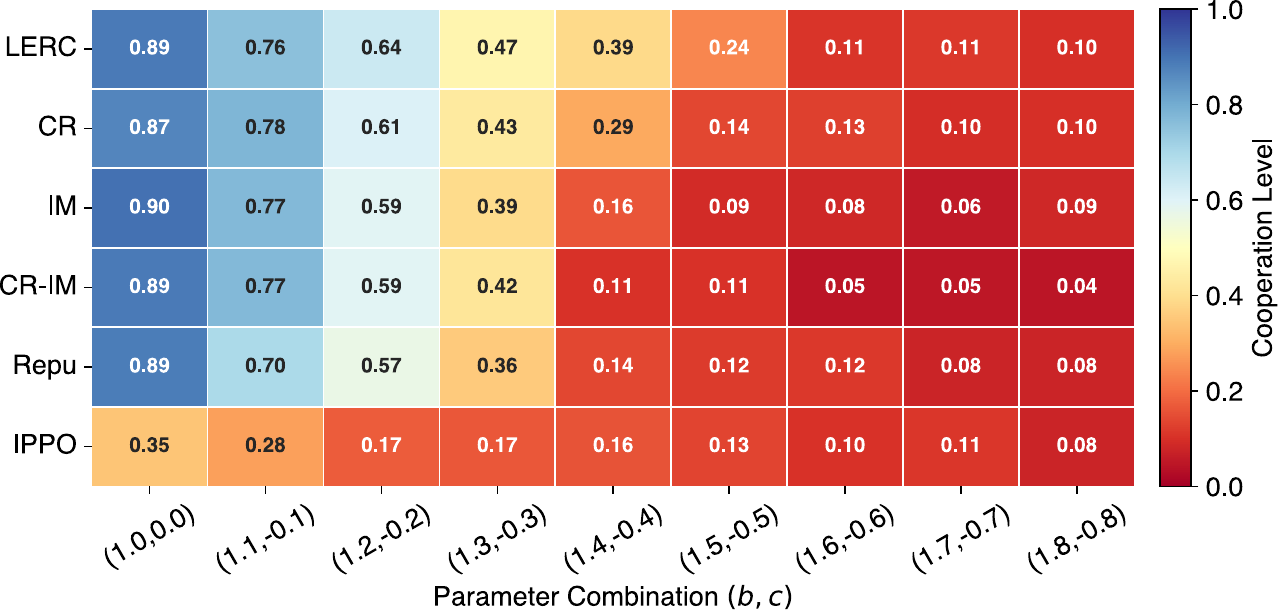}
    \caption{Ablation comparison between LERC and its component variants in matrix games across payoff combinations $(T,S)$. The full LERC agent achieves the highest performance, and systematically removing individual components degrades performance. Additional comparison of ablation variants with the IPPO baseline indicates that auxiliary reputation information alone can facilitate cooperation.}
    \label{fig: appendix_ablation_matrix}
\end{figure}

\begin{figure}[!t]
    \centering
    \includegraphics[width=0.6\linewidth]{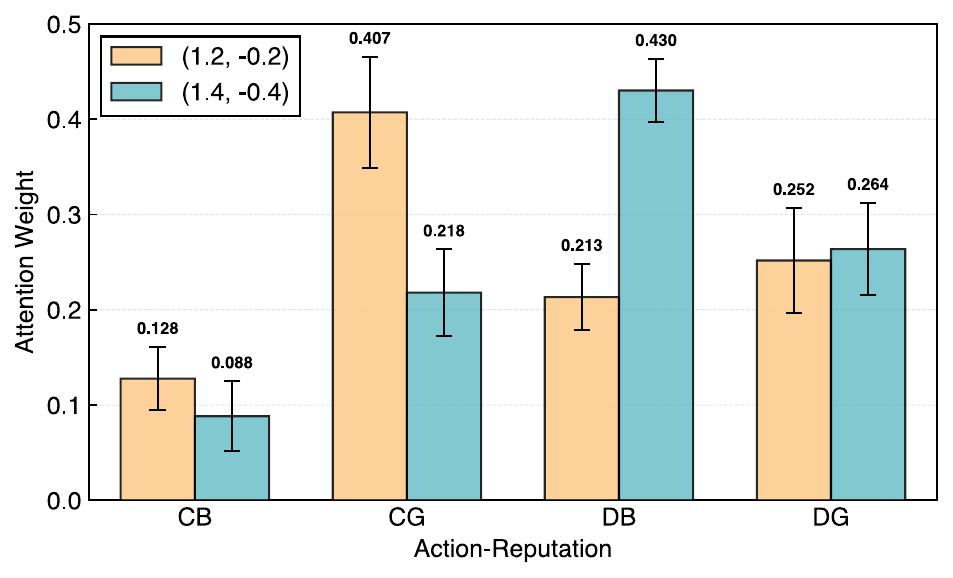}
    \caption{Attention weights over observed information in matrix games. LERC agents attend to different inputs, showing distinct patterns across dilemma settings. Contextual inputs are categorised by observed agent action and opponent reputation, with two payoff combinations representing weak and strong dilemma strength.}
    \label{fig: appendix_attention_weight}
\end{figure}

Building on the findings from the main text, we extend the ablation analysis by examining cooperation performance across multiple payoff combinations of $T$ and $S$ parameters, where the main text demonstrated that LERC with all components activated achieves superior cooperation rates and reputation assignment effectiveness under single payoff configurations. The training scheme and ablation design are illustrated in Fig.~\ref{fig: appendix_ablation_training_scheme}, which depicts how each variant is constructed by systematically removing individual components. Our extended analysis compares LERC against several systematically reduced variants: CR (consequence module only, IM disabled), IM (interaction measure only, consequence module disabled), CR-IM (both modules retained, attention head replaced with standard pooling), Repu (agents learn reputation assignment solely through independent PPO without other LERC components), and IPPO baseline (no reputation information available). As illustrated in Fig.~\ref{fig: appendix_ablation_matrix}, LERC consistently outperforms all variants across diverse payoff structures, confirming the robustness of the integrated architecture. Notably, when dilemma strength is weak (e.g., $T=1.2, S=-0.2$), even the simplified Repu variant, which utilises only reputation assignment trained via PPO, can facilitate improved group cooperation levels, underscoring the importance of reputation as auxiliary information for guiding agents toward prosocial behavioural patterns. Additionally, these results further confirm the essential role of the attention mechanism within the LERC architecture, as evidenced by the CR-IM variant achieving substantially lower cooperation levels compared to the complete LERC framework across all tested configurations.

To further investigate the contextual information that attention heads provide to the evaluation policy, we visualise the attention weights categorised by second-order norm format, where the attention weights for all observation information are organised according to agent action and opponent reputation. For instance, CG represents the scenario where the observed agent chooses cooperation when facing an opponent with good reputation. We compare the attention weight after training for two scenarios representing medium dilemma strength and strong dilemma strength in Fig.~\ref{fig: appendix_attention_weight}. The results demonstrate that LERC agents autonomously learn to selectively attend to specific behavioural patterns without explicit supervisory guidance. Under moderate social dilemma conditions, where payoff parameters $T$ and $S$ are configured as $(1.2,-0.2)$, agents exhibit heightened attention toward prosocial behavioural norms, specifically cooperative interactions with good opponents. Conversely, as dilemma strength intensifies, agents demonstrate a strategic reallocation of attention toward defection behaviours directed at poorly-reputed opponents. These findings suggest that the attention mechanism enables LERC agents to dynamically modulate their focus across distinct behavioural scenarios, thereby providing contextually-differentiated information streams that inform nuanced behavioural evaluation processes.

\subsubsection{Training with Fixed Defectors}
\label{sec: SI_fixed_defectors}

The populations above contain only learners. We also train LERC in the PD at $(T,S)=(1.2,-0.2)$ in a population of nine agents, two of which are fixed to unconditional defection (ALLD) throughout training. The IM variant of Section~\ref{sec: SI_matrix_ablation}, which keeps the learned evaluation and disables consequence reasoning, is trained under identical settings. Tab.~\ref{table: SI_fixed_defectors} reports the reputation that learners assign to other learners and to ALLD, their cooperation rate with each and their mean reward, averaged over the final $0.2$ million time-steps of training.

\begin{table}[!h]
\centering
\footnotesize
\caption{LERC and its IM variant trained with two fixed ALLD agents in the PD at $(T,S)=(1.2,-0.2)$. Values are means over 8 runs for LERC and 10 for IM.}
\label{table: SI_fixed_defectors}
\begin{tabular}{@{}lccccc@{}}
\toprule
& \multicolumn{2}{c}{\textbf{Reputation assigned to}} & \multicolumn{2}{c}{\textbf{Cooperation with}} & \\
\cmidrule(lr){2-3} \cmidrule(lr){4-5}
Algorithm & Learners & ALLD & Learners & ALLD & Learner reward \\
\midrule
\textbf{LERC} & 0.69 & 0.08 & 0.61 & 0.20 & 0.45 \\
IM & 0.57 & 0.08 & 0.43 & 0.15 & 0.32 \\
\bottomrule
\end{tabular}
\end{table}

LERC learners assign ALLD a reputation of $0.08$ against $0.69$ for other learners and cooperate with ALLD at $0.20$ against $0.61$ with other learners. Cooperation among learners thus stays close to the $0.64$ of the all-LERC population in Tab.~\ref{table: SI_matrix_performance_comparison} while defectors are present. The IM variant rates ALLD equally low, but its learners cooperate with one another at $0.43$ and earn a mean reward of $0.32$ against $0.45$ for LERC.

\subsection{Extended Sequential Social Dilemma Results}
\label{sec: SI_extended_result_coingame}

\subsubsection{Coin Game under Reduced Dilemma Strength}
\label{sec: SI_reduce_dilemma_coingame}
\begin{figure}[!t]
    \centering
    \includegraphics[width=1.0\linewidth]{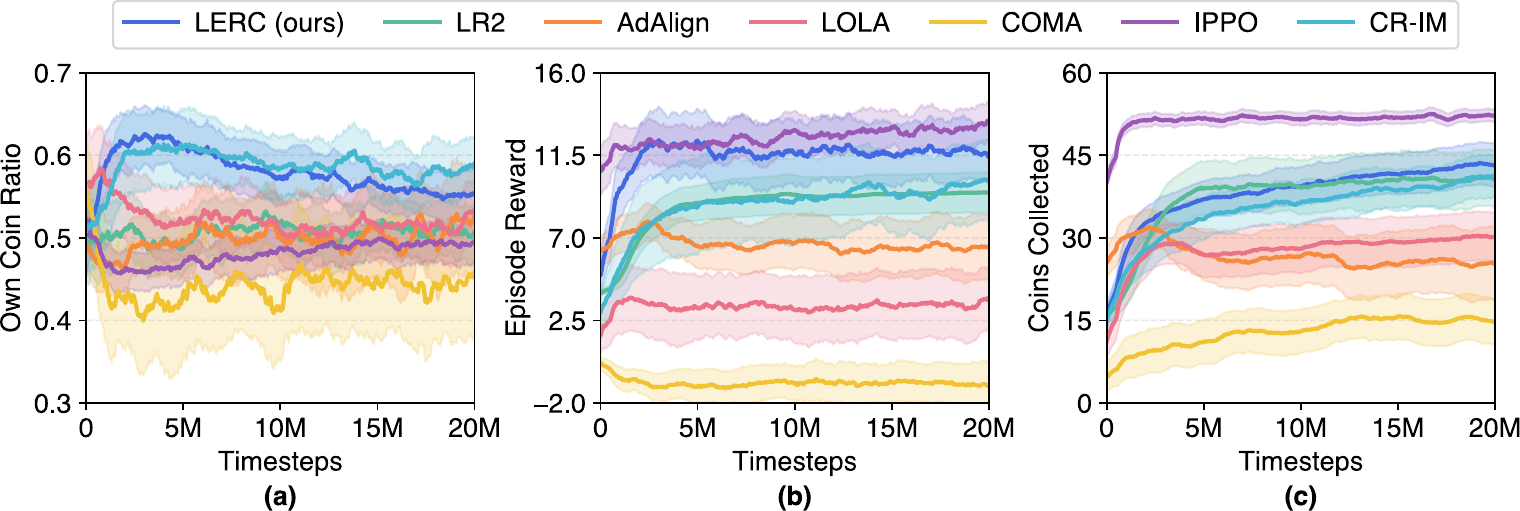}
    \caption{Learning curves of LERC and baseline in the coin game with less punishment.  LERC maintains effectiveness in promoting agents to collect same-coloured coins when defective behaviour is harder to detect. Performance is evaluated based on: (a) proportion of own coins collected, (b) total reward per episode, and (c) total coins collected per episode. }
    \label{fig: appendix_coingame_different_punishment}
\end{figure}

For the coin game in the main experiments, we set the collection reward at $+1$ and the punishment at $-2$ when another agent collects the corresponding colour coin. To validate the generalizability of LERC, we conduct additional experiments with adjusted punishment of $-1$ while maintaining the collection reward at $+1$, comparing LERC performance against baseline methods. This configuration corresponds to reduced dilemma strength within the coin game setting, while simultaneously making defective behaviour harder to detect, thereby creating a more challenging environment for reputation-based mechanisms.

\begin{table}[htbp]
\centering
\footnotesize
\caption{Performance comparison in the coin game under two punishment levels ($P_{\mathrm{pen}}$)}
\label{table:SI_coin_results_comparison}
\resizebox{\textwidth}{!}{%
\begin{tabular}{@{}lccccccc@{}}
\toprule
& \multicolumn{7}{c}{\textbf{Methods}} \\
\cmidrule(lr){2-8}
Metric & LERC & LR2 & AdAlign & LOLA & COMA & IPPO & CR-IM \\
\midrule
\textbf{Own Coin} \\
$P_{\mathrm{pen}} $= -2 & \textbf{0.74}\scriptsize{$\pm$0.06} & 0.55\scriptsize{$\pm$0.03} & 0.70\scriptsize{$\pm$0.03} & 0.58\scriptsize{$\pm$0.07} & 0.44\scriptsize{$\pm$0.10} & 0.51\scriptsize{$\pm$0.02} & 0.68\scriptsize{$\pm$0.02} \\
$P_{\mathrm{pen}} $= -1 & 0.55\scriptsize{$\pm$0.04} & 0.52\scriptsize{$\pm$0.01} & 0.51\scriptsize{$\pm$0.06} & 0.51\scriptsize{$\pm$0.05} & 0.46\scriptsize{$\pm$0.12} & 0.49\scriptsize{$\pm$0.01} & \textbf{0.58}\scriptsize{$\pm$0.03} \\
\midrule
\textbf{Reward} \\
$P_{\mathrm{pen}} $= -2 & \textbf{8.64}\scriptsize{$\pm$3.05} & 1.34\scriptsize{$\pm$1.48} & 6.92\scriptsize{$\pm$1.79} & 3.32\scriptsize{$\pm$3.43} & -1.34\scriptsize{$\pm$2.05} & 0.40\scriptsize{$\pm$0.78} & 5.42\scriptsize{$\pm$1.19} \\
$P_{\mathrm{pen}} $= -1 & 12.38\scriptsize{$\pm$3.56} & 9.50\scriptsize{$\pm$2.67} & 6.30\scriptsize{$\pm$4.83} & 3.26\scriptsize{$\pm$4.91} & -0.86\scriptsize{$\pm$2.98} & \textbf{12.81}\scriptsize{$\pm$0.22} & 10.01\scriptsize{$\pm$5.43} \\
\midrule
\textbf{Coins} \\
$P_{\mathrm{pen}} $= -2 & 34.50\scriptsize{$\pm$4.87} & 49.05\scriptsize{$\pm$2.10} & 43.47\scriptsize{$\pm$8.77} & 31.54\scriptsize{$\pm$11.52} & 12.12\scriptsize{$\pm$10.75} & \textbf{51.04}\scriptsize{$\pm$0.40} & 29.79\scriptsize{$\pm$4.77} \\
$P_{\mathrm{pen}} $= -1 & 43.54\scriptsize{$\pm$11.74} & 40.69\scriptsize{$\pm$12.42} & 24.77\scriptsize{$\pm$17.99} & 30.40\scriptsize{$\pm$12.46} & 14.87\scriptsize{$\pm$12.55} & \textbf{52.00}\scriptsize{$\pm$0.32} & 41.21\scriptsize{$\pm$9.37} \\
\midrule
\textbf{Own Rep.} \\
$P_{\mathrm{pen}} $= -2 & \textbf{0.64}\scriptsize{$\pm$0.15} & 0.62\scriptsize{$\pm$0.18} & - & - & - & - & 0.57\scriptsize{$\pm$0.16} \\
$P_{\mathrm{pen}} $= -1 & 0.53\scriptsize{$\pm$0.12} & 0.53\scriptsize{$\pm$0.19} & - & - & - & - & \textbf{0.61}\scriptsize{$\pm$0.09} \\
\midrule
\textbf{Other Rep.} \\
$P_{\mathrm{pen}} $= -2 & \textbf{0.07}\scriptsize{$\pm$0.07} & 0.59\scriptsize{$\pm$0.18} & - & - & - & - & 0.07\scriptsize{$\pm$0.05} \\
$P_{\mathrm{pen}} $= -1 & 0.20\scriptsize{$\pm$0.04} & 0.53\scriptsize{$\pm$0.20} & - & - & - & - & \textbf{0.20}\scriptsize{$\pm$0.08} \\
\bottomrule
\end{tabular}%
}
\end{table}

For comparison, we conduct additional experiments where agents are trained with LERC and its variant (attention-ablated CR-IM), alongside LR2, AdAlign, LOLA, COMA, and IPPO baselines. The results from Fig.~\ref{fig: appendix_coingame_different_punishment} and Tab.~\ref{table:SI_coin_results_comparison} demonstrate several key findings. First, LERC maintains its effectiveness in promoting prosocial behaviour under these conditions, achieving the highest level for the collecting own coin ratio, comparable to the CR-IM ablation. Second, the attention mechanism proves crucial for overall performance: while both LERC and its ablation variant achieve similar prosocial outcomes, LERC with the complete attention head demonstrates superior capability to collect more coins, resulting in higher episode rewards than the attention ablation method. Interestingly, under this less punitive environment, the IPPO baseline achieves the highest episode reward by encouraging the most aggressive coin collection strategy. However, this comparison reveals an important trade-off: while LERC agents exhibit more prosocial behaviour and achieve nearly equivalent episode reward performance to IPPO agents, their prosocial inclinations provide significant advantages under harsh dilemma scenarios where aggressive strategies fail. This demonstrates that LERC successfully balances immediate reward optimisation with long-term cooperative stability across varying environmental conditions.

\subsubsection{League Evaluation in the Coin Game}
\label{sec: SI_league_results_coingame}
\begin{figure}[htbp]
    \centering
    \includegraphics[width=0.6\linewidth]{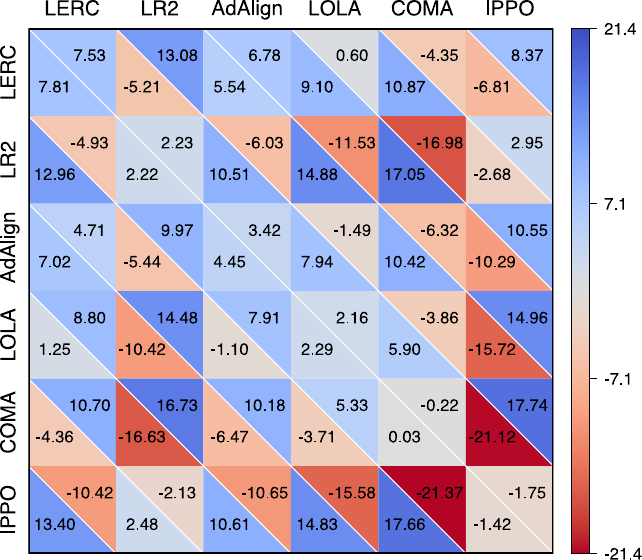}
    \caption{League results of LERC against baseline agents in coin game. LERC maintains cooperative collection behaviour when paired with different learning partners. The lower value in each cell belongs to the row method. Values are rewards averaged over seeds and 10 episodes.}
    \label{fig: appendix_coingame_full_league_results}
\end{figure}

To complement the league results reported in Fig.~\ref{fig: coin_league_results}, we present the full pairwise evaluation of all policies in the coin game in Fig.~\ref{fig: appendix_coingame_full_league_results}. Each cell contains two values: the lower value is the episode reward earned by the row agent and the upper value is the episode reward earned by the column agent, averaged across seeds with 10 episodes per pairing. Each pairing appears twice because the two orderings were evaluated independently, so the two entries differ. Along the diagonal, LERC achieves a self-play reward of around 7.7, almost twice the AdAlign value and more than three times that of LR2 and LOLA, while COMA and IPPO fail to reach mutual cooperation. Off the diagonal, LERC is the only method whose pairing with IPPO produces a clearly positive joint reward, whereas LR2 and AdAlign yield joint rewards near zero and LOLA and COMA yield negative joint rewards under the same opponent. Against AdAlign, LERC and AdAlign return balanced positive rewards, and against LOLA and COMA LERC remains clearly positive while its opponents collect close to or below zero. These results reinforce the findings in the main text and highlight LERC's ability to maintain cooperative behaviour across diverse pairings while sustaining the highest joint outcomes.

\subsubsection{Further Evaluation in Commons Harvest Open}
\label{sec: SI_harvest_further}
Fig.~\ref{fig: harvest_eval_result} summarises each Harvest episode by its mean reward and Gini coefficient. To see how the lowest earners fare, the frozen policies of each method were re-evaluated in self-play over 20 episodes with the return of every agent recorded. The two lowest returns of an episode average $6.38$ for LERC against $5.33$ for IPPO and $0.35$ for LR2, while AdAlign reaches $9.45$. LERC optimises individual reward with no fairness term, whereas AdAlign shapes its gradient by the opponent advantage. We further place the frozen policies in the two Melting Pot test scenarios of Commons Harvest Open, where five focal agents share the map with two pretrained bots that harvest unsustainably. In the first scenario the bots also zap other players. Over 10 episodes each, LERC focal agents collect $2.5$ and $5.1$ times as many apples as Random ones, against $2.6$ and $3.7$ for IPPO, $1.6$ and $2.9$ for LR2 and $1.4$ and $2.3$ for AdAlign.

\subsection{Evaluation Trajectories in Commons Harvest Open}
\label{sec: SI_illustration_harvest}
\begin{figure}[h]
    \centering
    \includegraphics[width=1\linewidth]{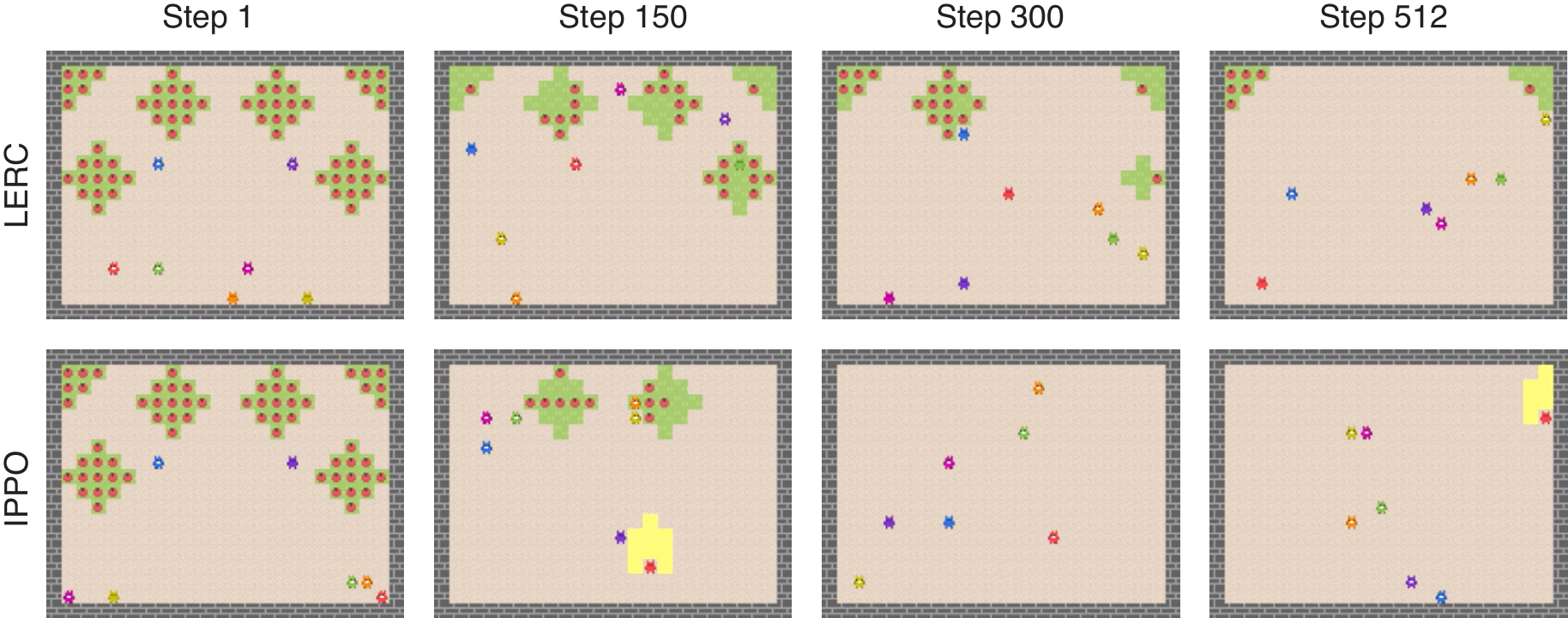}
    \caption{Frames of evaluation trajectories between LERC and IPPO in Commons Harvest Open. Qualitatively, LERC agents (first row) maintain sustainable harvesting and preserve apple regrowth, while IPPO agents (second row) rapidly exhaust the shared resource. The evaluated scenario includes a fixed population of 7 copies of the evaluated policy. }
    \label{fig: appendix_harvest_frames}
\end{figure}

Finally, we render evaluation trajectories of LERC and IPPO agents in the Commons Harvest Open environment to provide qualitative insight into the learned behaviour pattern. The evaluation is conducted in a setting with a fixed population of seven agents, where each agent is instantiated as a copy of the evaluated policy. As shown in Fig.~\ref{fig: appendix_harvest_frames}, LERC agents harvest at a sustainable rate throughout the episode, allowing apple patches to regrow between steps. In contrast, IPPO agents consume resources aggressively, leading to full depletion by the middle of the episode. This visual comparison confirms the effectiveness of LERC in addressing challenges in SSDs by promoting long-term resource preservation over short-sighted exploitation. Full animated trajectories are available on the project page.

\end{document}